\pdfoutput=1
\RequirePackage{fix-cm}
\documentclass[journal]{IEEEtran}

\usepackage{cite}
\usepackage{amsmath,amssymb,amsfonts,amsthm}
\newtheorem{proposition}{Proposition}
\usepackage{array}
\usepackage{booktabs}
\usepackage{tabularray}
\UseTblrLibrary{booktabs}
\usepackage{graphicx}
\usepackage{microtype}
\usepackage{placeins}
\usepackage[ruled,vlined,linesnumbered]{algorithm2e}
\SetAlgoNlRelativeSize{0}
\usepackage{textcomp}
\usepackage{xcolor}
\usepackage[hyphens]{url}
\usepackage[hidelinks]{hyperref}
\usepackage[acronym]{glossaries}
\glsdisablehyper
\usepackage{cleveref}
\crefname{figure}{Fig.}{Figs.}
\Crefname{figure}{Fig.}{Figs.}
\crefname{equation}{Eq.}{Eqs.}
\Crefname{equation}{Eqs.}{Eqs.}
\crefname{table}{Table}{Tables}
\Crefname{table}{Table}{Tables}
\crefname{section}{Section}{Sections}
\Crefname{section}{Section}{Sections}
\crefname{algorithm}{Algorithm}{Algorithms}
\Crefname{algorithm}{Algorithm}{Algorithms}
\crefname{proposition}{Proposition}{Propositions}
\Crefname{proposition}{Proposition}{Propositions}
\usepackage{siunitx}
\usepackage{xspace}

\DeclareMathSizes{8}{8}{7.3}{7.2}
\DeclareMathSizes{9}{9}{7.3}{7.2}
\DeclareMathSizes{10}{10}{7.4}{7.2}
\DeclareSIUnit[quantity-product = ]\percent{\%}

\graphicspath{{figures/}}
\newcommand{\SysName}{\textup{Orrery}\xspace}
\newcommand{\CsrName}{\textup{Orrery-CSR}\xspace}

\newcommand{\R}{\mathbb{R}}
\newcommand{\Z}{\mathbb{Z}}
\newcommand{\Nrhs}{N_{\mathrm{rhs}}}
\newcommand{\nnz}{\mathrm{nnz}}
\newcommand{\relL}{\mathrm{rel}_{L_2}}
\newcommand{\errF}{\mathrm{err}_{F}}

\newacronym{gpu}{GPU}{graphics processing unit}
\newacronym{cpu}{CPU}{central processing unit}
\newacronym{hpc}{HPC}{high-performance computing}
\newacronym{fp64}{FP64}{IEEE-754 double precision}
\newacronym{fp32}{FP32}{IEEE-754 single precision}
\newacronym{fp16}{FP16}{IEEE-754 half precision}
\newacronym{fp8}{FP8}{8-bit floating point}
\newacronym{fp4}{FP4}{4-bit floating point}
\newacronym{int8}{INT8}{8-bit signed integer}
\newacronym{int32}{INT32}{32-bit signed integer}
\newacronym{int64}{INT64}{64-bit signed integer}
\newacronym{crt}{CRT}{Chinese Remainder Theorem}
\newacronym{rns}{RNS}{residue number system}
\newacronym{gemm}{GEMM}{general matrix--matrix multiplication}
\newacronym{spmm}{SpMM}{sparse--dense matrix multiplication}
\newacronym{csr}{CSR}{compressed sparse row}
\newacronym{bsr}{BSR}{block sparse row}
\newacronym{sm}{SM}{streaming multiprocessor}
\newacronym{smem}{SMEM}{shared memory}
\newacronym{dram}{DRAM}{dynamic random-access memory}
\newacronym{pcie}{PCIe}{Peripheral Component Interconnect Express}
\newacronym{sass}{SASS}{GPU machine code}
\newacronym{ptx}{PTX}{Parallel Thread Execution}
\newacronym{rhs}{RHS}{right-hand side}
\newacronym{rne}{RNE}{round-to-nearest-even}
\newacronym{medape}{MedAPE}{median absolute percentage error}
\newacronym{dma}{DMA}{direct memory access}
\newacronym{alu}{ALU}{arithmetic logic unit}
\newacronym{imma}{IMMA}{integer matrix multiply--accumulate}

\newcommand{\PaperTitle}{%
  Orrery: Structure-Aware Sparse Emulation with a Zero-FP64 Tensor Core Datapath%
}

\newcommand{\PaperAuthors}{%
  \author{Yunxiang~He$^{*}$, Quanyu~Chen$^{*}$, and Xin~Lou%
  \thanks{$^{*}$Yunxiang~He and Quanyu~Chen contributed equally to this work.}%
  \thanks{The authors are with the School of Information Science and Technology, ShanghaiTech University, Shanghai 201210, China (\mbox{e-mail:} \{heyx2025, chenqy2026, louxin\}@shanghaitech.edu.cn). Corresponding author: Xin~Lou.}%
  }%
}

\newcommand{\PaperMarkBoth}{Preprint}

\newcommand{\MetricDenseCsrMaxBlackwell}{17.23} 
\newcommand{\MetricDenseGemmulMaxBlackwell}{5.20} 
\newcommand{\MetricDenseGemmulBestGmBlackwell}{2.51} 
\newcommand{\MetricOlafuOursMs}{42.5} 
\newcommand{\MetricOlafuOursTflops}{198.1} 
\newcommand{\MetricOlafuOursSparseGflops}{771.3} 
\newcommand{\MetricOlafuOursGb}{2.4} 
\newcommand{\MetricOlafuGemmulMs}{221.0} 
\newcommand{\MetricOlafuGemmulGb}{14.6} 
\newcommand{\MetricOlafuCublasltMs}{5058.7} 
\newcommand{\MetricOlafuCublasltGb}{5.4} 
\newcommand{\MetricOlafuCsrMs}{123.4} 
\newcommand{\MetricOlafuBsrMs}{48.7} 
\newcommand{\MetricOlafuCsrRatio}{2.9} 
\newcommand{\MetricOlafuBsrRatio}{1.14} 
\newcommand{\MetricOlafuMemReduce}{6.0} 
\newcommand{\MetricDenseGemmulBestGmAda}{2.26} 
\newcommand{\MetricDenseCsrMaxAmpere}{21.06} 
\newcommand{\MetricDenseGemmulBestGmAmpere}{2.16} 
\newcommand{\MetricDenseMaxRelErr}{9.52e-16} 
\newcommand{\MetricDenseCsrGmLow}{3.69} 
\newcommand{\MetricDenseCsrGmHigh}{4.01} 
\newcommand{\MetricDenseBsrGmLow}{1.93} 
\newcommand{\MetricDenseBsrGmHigh}{2.13} 
\newcommand{\MetricDenseGemmulGmLow}{2.36} 
\newcommand{\MetricDenseGemmulGmHigh}{2.77} 
\newcommand{\MetricDenseGemmulFourteenGmLow}{2.14} 
\newcommand{\MetricDenseGemmulFourteenGmHigh}{2.47} 
\newcommand{\MetricCsrSixFourGmBlackwell}{1.29} 
\newcommand{\MetricCsrBsrGmBlackwell}{2.79} 
\newcommand{\MetricCsrActMaxAda}{13.71} 
\newcommand{\MetricCsrSixFourGmAda}{1.11} 
\newcommand{\MetricCsrBsrGmAda}{2.89} 
\newcommand{\MetricCsrBsrGmAmpere}{3.66} 
\newcommand{\MetricCsrActGmLow}{2.18} 
\newcommand{\MetricCsrActGmHigh}{2.50} 
\newcommand{\MetricCsrAllGmLow}{2.06} 
\newcommand{\MetricCsrAllGmHigh}{2.34} 
\newcommand{\MetricCsrMaxRelErr}{2.09e-16} 
\newcommand{\MetricCsrFourKMaxRelErr}{2.04e-16} 
\newcommand{\MetricZeroFpSixFourPpBlackwell}{1.18} 
\newcommand{\MetricZeroFpSixFourEtwoEBlackwell}{1.05} 
\newcommand{\MetricZeroFpSixFourPpAda}{1.26} 
\newcommand{\MetricZeroFpSixFourEtwoEAda}{1.14} 
\newcommand{\MetricZeroFpSixFourPpAmpere}{1.38} 
\newcommand{\MetricZeroFpSixFourEtwoEAmpere}{1.16} 
\newcommand{\MetricOffloadDevBlackwell}{9.32} 
\newcommand{\MetricOffloadHostBlackwell}{4.14} 
\newcommand{\MetricOffloadDevAda}{123.44} 
\newcommand{\MetricOffloadHostAda}{1.52} 
\newcommand{\MetricOffloadDevAmpere}{22.00} 
\newcommand{\MetricOffloadHostAmpere}{1.79} 
\newcommand{\MetricOvfCrossBlackwell}{74.1} 
\newcommand{\MetricOvfCrossAda}{74.4} 
\newcommand{\MetricOvfCrossAmpere}{80.9} 
\newcommand{\MetricOvfMaxRelErr}{1.65e-15} 
\newcommand{\MetricZeroFpSixFourKernels}{70} 
\newcommand{\MetricStrictZeroKernels}{85} 
\newcommand{\MetricModelPoints}{690} 
\newcommand{\MetricModelMedApe}{3.76} 
\newcommand{\MetricPcieSpan}{33.5} 

\hypersetup{
  pdftitle={\PaperTitle},
  pdfauthor={Yunxiang He, Quanyu Chen, and Xin Lou},
  pdfkeywords={Sparse matrix multiplication, double-precision emulation, Ozaki scheme II, Chinese Remainder Theorem, Tensor Cores, GPU architecture}
}

\begin{document}
\raggedbottom
\bstctlcite{IEEEexample:BSTcontrol}

\title{\PaperTitle}
\PaperAuthors

\markboth{\PaperMarkBoth}{}

\maketitle

\begin{abstract}
Scientific sparse matrix multiplication requires \gls{fp64} accuracy, whereas consumer and inference \glspl{gpu} provide 1:64 native \gls{fp64} throughput or omit \gls{fp64} pipelines altogether.
Dense \gls{crt}-based Ozaki-II libraries recover \gls{fp64} on \gls{int8} Tensor Cores, yet they materialize dense workspaces on sparse matrices and rely on native \gls{fp64} hardware for scaling and reconstruction.
We present \SysName{}, a structure-aware sparse Ozaki-II engine whose zero-\gls{fp64} core datapath runs quantization, sparse \gls{int8} Tensor Core multiplication, coalesced integer overflow accumulation, and single-rounding 192-bit \gls{crt} reconstruction on integer and Tensor Core units.
Format-specific backends select active-block packing (\texttt{PAIR16}), shared-mask 2:4 tiling, or \gls{csr} strip condensation (\CsrName{}), paired with a directed-rounding \gls{fp32} column error certificate proving $\relL < \num{2e-15}$ on every passing column—retrying only uncertified columns and falling back matrix-wide on non-finite or $B$-underflow triggers.
Across RTX~5090, RTX~4090, and RTX~3090~Ti on nine SuiteSparse matrices ($s{=}17$), \SysName{} runs \MetricDenseGemmulGmLow{}--\MetricDenseGemmulGmHigh{}$\times$ faster than GEMMul8 ($s{=}17$, \texttt{fast=1}) with up to \MetricOlafuMemReduce{}$\times$ smaller workspace.
At $\Nrhs{=}4096$, \CsrName{} speeds up steady-state solves by \MetricCsrActGmLow{}--\MetricCsrActGmHigh{}$\times$ over tuned \texttt{cuSPARSE} \gls{csr} across 25 active matrices; in a separate paired $s{=}15$ device-resident study, on-device integer execution runs \MetricOffloadDevBlackwell{}$\times$ faster than multi-stream \acrshort{cpu} offloading over \acrshort{pcie}~5.0.
\end{abstract}

\glsresetall

\begin{IEEEkeywords}
Sparse matrix multiplication, double-precision emulation, Ozaki scheme II, Chinese Remainder Theorem, Tensor Cores, GPU architecture.
\end{IEEEkeywords}

\section{Introduction}
\label{sec:intro}

\begin{figure*}[t]
  \centering
  \includegraphics[width=\textwidth]{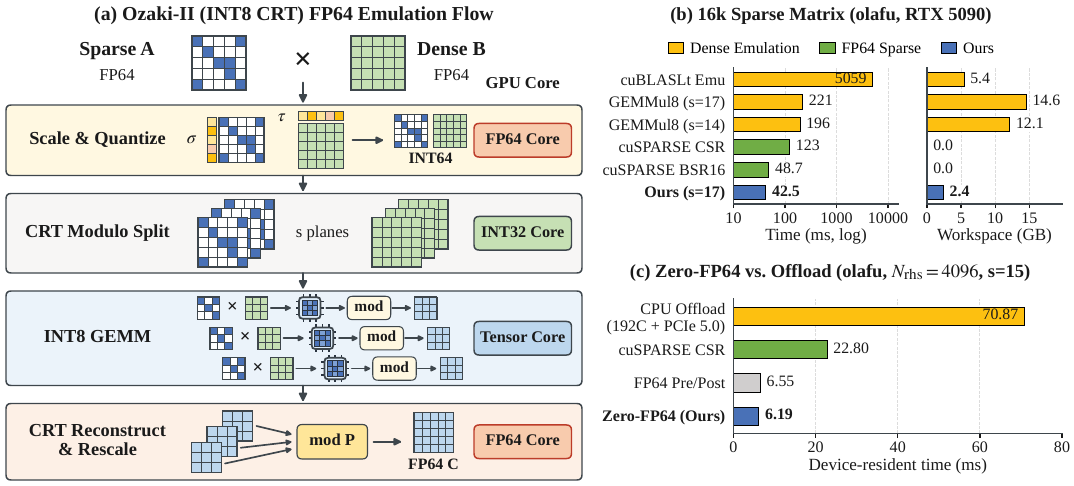}
  \caption{Motivation for on-device zero-\acrshort{fp64} sparse Ozaki-II emulation. (a) Four-stage \acrshort{crt}-based Ozaki-II data flow and \acrshort{gpu} core mapping in conventional libraries (such as GEMMul8), where scaling and \acrshort{crt} reconstruction execute on \acrshort{fp64} cores. (b) Measured RTX~5090 latency and workspace on \texttt{olafu} ($M{=}K{=}\num{16146}$, padded to $N_{\mathrm{rhs}}{=}\num{16384}$, $N_u{=}\num{16146}$ effective columns): dense emulation libraries inflate latency and workspace, while \SysName{} packs active $16\times16$ tiles at the same $s{=}17$ modulus count. (c) Device-resident \texttt{olafu} ($N_{\mathrm{rhs}}{=}4096$, $s{=}15$): host \acrshort{cpu} offload (\SI{70.87}{\milli\second}, standalone offload benchmark) versus three device-side backends (\SI{22.80}{\milli\second}, \SI{6.55}{\milli\second}, and \SI{6.19}{\milli\second}) from the pre/post-processing study (cross-benchmark ratio $11.5\times$; in-benchmark paired ratio $12.03\times$, \Cref{sec:meth-baselines}).}
  \label{fig:motivation}
\end{figure*}

Finite-element structural solvers, fluid-dynamics codes, electronic-structure calculations, and block Krylov methods rely on \gls{fp64} arithmetic for numerical stability and convergence \cite{higham2002accuracy,saad2003iterative,ieee754_2019}.
A recurring bottleneck in these workloads is multiplying a large sparse matrix $A \in \R^{M \times K}$ (typically stored in \gls{csr} format) by a dense multi-\gls{rhs} matrix $B \in \R^{K \times \Nrhs}$, known as \gls{spmm}.
On consumer and inference \glspl{gpu} such as RTX~5090, RTX~4090, and RTX~3090~Ti, native \gls{fp64} throughput is provisioned at 1:64 of single precision, while several AI-oriented accelerators omit \gls{fp64} pipelines altogether.
As a concrete example, multiplying the \num{16146}-row structural matrix \texttt{olafu} (99.61\% zeros) by a \num{16384}-column dense block on RTX~5090 takes \SI{\MetricOlafuCsrMs}{\milli\second} in default \texttt{cuSPARSE} \gls{csr} and \SI{\MetricOlafuBsrMs}{\milli\second} in \texttt{cuSPARSE} \gls{bsr}16, while dense \gls{fp64} emulation via GEMMul8 ($s{=}17$, \texttt{fast=1}) takes \SI{\MetricOlafuGemmulMs}{\milli\second} and \SI{\MetricOlafuGemmulGb}{\giga\byte} of workspace.
At the exact same modulus count ($s{=}17$), skipping empty $16\times16$ blocks lets \SysName{} finish the same product in \SI{\MetricOlafuOursMs}{\milli\second} using \SI{\MetricOlafuOursGb}{\giga\byte} of workspace (\Cref{fig:motivation}(b)).

Floating-point emulation recovers high precision on low-precision matrix engines by splitting \gls{fp64} operands into slices or integer residues, executing the matrix products on Tensor Cores, and reconstructing an \gls{fp64} output \cite{ozaki2012errorfree,ootomo2024dgemm,ozaki2026scheme2}.
Among these schemes, the \gls{crt}-based Ozaki scheme~II \cite{ozaki2026scheme2,uchino2025scw} scales linearly in the number of moduli $s$, avoiding the $O(s^2)$ cross-product growth of positional Ozaki-I splitting \cite{ozaki2012errorfree,mukunoki2020dgemm}.
Existing \gls{fp64} emulators face three constraints on scientific sparse matrices.
Dense libraries such as \gls{crt}-based GEMMul8 \cite{uchino2025scw} and NVIDIA's fixed-point \texttt{cuBLASLt} emulation \cite{nvidia2025cublasemu} ignore sparsity, paying dense arithmetic cost and multi-gigabyte workspaces even at 95--99.9\% zeros.
Moreover, dense Ozaki-II libraries execute scaling and \gls{crt} reconstruction on native \gls{fp64} cores, whereas offloading those stages to a host \gls{cpu} over \gls{pcie} inflates operand traffic by $s/8$ ($1.875\times$ at $s{=}15$ and $2.125\times$ at $s{=}17$).
Finally, physical matrices often mix entries spanning tens of orders of magnitude within a row, demanding both balanced range scaling and a rigorous runtime error certificate that guards against cancellation without discarding valid columns.

We design and evaluate \SysName{}, a structure-aware sparse Ozaki-II engine whose end-to-end emulation datapath—from bit-level quantization through sparse \gls{int8} Tensor Core multiplication, overflow accumulation, 192-bit \gls{crt} reconstruction, and per-column error certification—executes without native \gls{fp64} instructions.
Our main contributions are:

\begin{itemize}
  \item \textbf{Zero-\gls{fp64} single-rounding datapath with a formal column certificate (\Cref{sec:design-zerofp64,sec:design-guard}).}
  \SysName{} performs bit-exact IEEE-754 integer quantization, 192-bit \gls{crt} reconstruction, and direct IEEE-754 packing entirely on integer units, paired with a directed-rounding \gls{fp32} column error certificate—verified at zero \gls{fp64} \gls{sass} instructions across all \MetricZeroFpSixFourKernels{} core kernels (and all \MetricStrictZeroKernels{} device kernels with zero exclusions in strict zero-\gls{fp64} builds).
  Every passing column satisfies $\relL < \num{2e-15}$, while certificate-only failures selectively retry only failing columns (and non-finite or $B$-underflow conditions fall back matrix-wide) via native libraries or host \texttt{long double} accumulation.

  \item \textbf{Structure-aware block and \gls{csr}-native scheduling (\Cref{sec:design-pack,sec:design-csr}).}
  A single-pass bit analyzer and router dispatches block-structured matrices to compact active $16\times16$ tile lists (\texttt{PAIR16}) or hybrid 2:4/dense tiling, while \CsrName{} handles large irregular \gls{csr} matrices by condensing active columns within 16-row strips (\texttt{COND16}) and staging right-hand-side tiles through bank-conflict-free shared memory.

  \item \textbf{Shared 2:4 metadata and coalesced integer overflow merge (\Cref{sec:design-pack,sec:design-zerofp64,sec:eval-ablation}).}
  All $s$ residue planes share one 2:4 mask, cutting metadata storage by $14$--$17\times$ with no measured throughput loss.
  Excess entries in overfull 2:4 quartets accumulate in exact 192-bit integer arithmetic by reusing spent $B$ residue buffers and merge directly into the \gls{crt} sum before the single IEEE-754 rounding, matching dense Ozaki-II bit-for-bit with zero extra peak workspace.

  \item \textbf{Cross-generation evaluation and offload regime modeling (\Cref{sec:eval}).}
  We measure latency, workspace scaling, and certified accuracy across Blackwell, Ada Lovelace, and Ampere \glspl{gpu} on 27 SuiteSparse matrices up to \num{150102} rows, and validate a finite-slab offload model across a \MetricPcieSpan{}$\times$ \gls{pcie} bandwidth span to map when on-device integer execution beats multi-stream \gls{cpu} offloading.
\end{itemize}

\section{Background and Motivation}
\label{sec:background}

\subsection{Ozaki Scheme II and Hardware Execution Mapping}
\label{sec:bg-ozaki2}

\begin{figure*}[t]
  \centering
  \includegraphics[width=\textwidth]{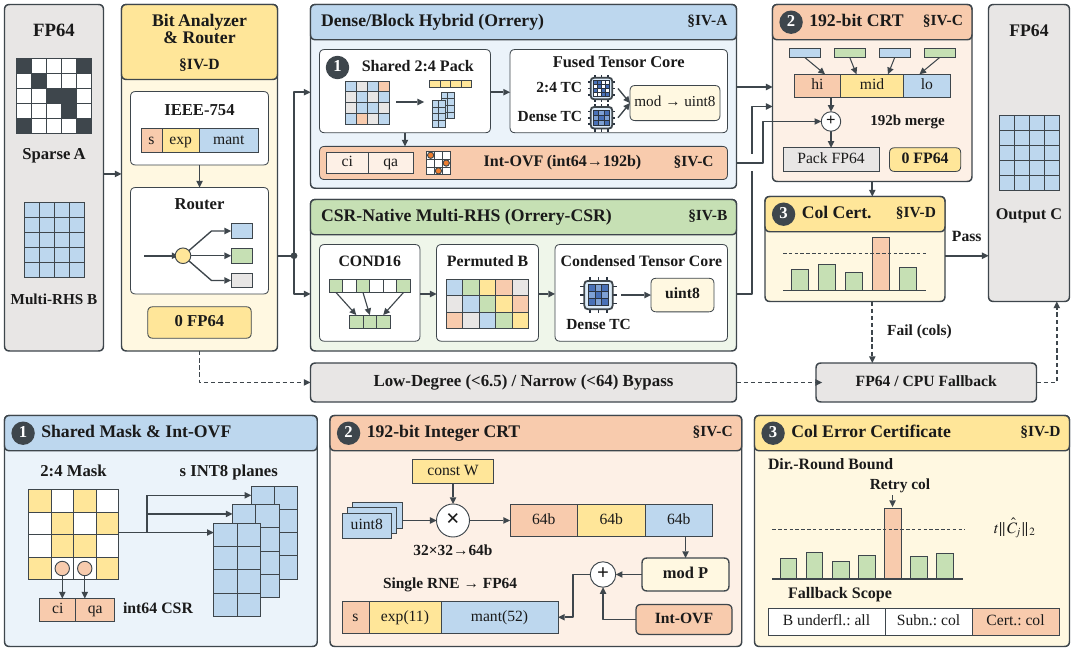}
  \caption{System overview of \SysName{}. The core emulation datapath executes with zero native \acrshort{fp64} instructions on integer units, \acrshort{int8} Tensor Cores, and directed-rounding \acrshort{fp32} certificate arithmetic (\MetricZeroFpSixFourKernels{} core kernels in default builds; all \MetricStrictZeroKernels{} kernels in strict zero-\acrshort{fp64} builds). Dense/block and \acrshort{csr} entry points select internal routing across the dense/block hybrid path (\Cref{sec:design-pack}), the \acrshort{csr}-native multi-\acrshort{rhs} backend (\Cref{sec:design-csr}), or fallback bypass on low-degree ($<6.5$ nnz/row) or narrow ($\Nrhs < 64$) \acrshort{csr} inputs. Overfull 2:4 entries accumulate in exact integer arithmetic (\texttt{Int-OVF}) and merge directly into the 192-bit \acrshort{crt} sum before single IEEE-754 rounding. Numbered insets~(1)--(3) detail shared 2:4 packing with \texttt{int64} overflow, 192-bit single-rounding \acrshort{crt} reconstruction, and the directed-rounding column error certificate.}
  \label{fig:overview}
\end{figure*}

Given $A \in \R^{M \times K}$ and $B \in \R^{K \times \Nrhs}$ in \gls{fp64}, \gls{crt}-based Ozaki scheme~II \cite{ozaki2026scheme2,uchino2025scw} emulates $C = AB$ in four stages (\Cref{fig:motivation}(a)).
First, each row $i$ of $A$ and column $j$ of $B$ receives a power-of-two shift $2^{\sigma_i}$ and $2^{\tau_j}$ so that scaled entries round to signed integers $\hat{A}_{ik}, \hat{B}_{kj} \in \Z$ whose exact integer inner product fits inside a target modulus product $P = \prod_{r=1}^{s} p_r$ formed by $s$ pairwise coprime moduli $p_r \le 256$.
Second, each scaled integer matrix is reduced modulo every $p_r$ into $s$ centered \gls{int8} residue planes:
\begin{equation}
  A^{(r)} = \hat{A} \bmod p_r, \qquad B^{(r)} = \hat{B} \bmod p_r, \qquad r = 1,\dots,s.
  \label{eq:crt-split}
\end{equation}
Third, $s$ independent \gls{int8} matrix multiplications compute residue products $C^{(r)} = (A^{(r)} B^{(r)}) \bmod p_r$ on \gls{int8} Tensor Cores with \gls{int32} accumulation.
Fourth, \gls{crt} reconstruction recovers the exact integer product $Q_C = \hat{A}\hat{B}$ via precomputed constants $W_r = (P/p_r)\big[(P/p_r)^{-1} \bmod p_r\big]$ and rescales it into the floating-point approximation $\tilde{C}$:
\begin{equation}
\begin{aligned}
  (Q_C)_{ij} &= \operatorname{symmod}\!\left(\sum_{r=1}^{s} W_r \, C^{(r)}_{ij},\; P\right), \\
  \tilde{C}_{ij} &= 2^{-\sigma_i-\tau_j}\,(Q_C)_{ij},
\end{aligned}
  \label{eq:crt-reconstruct}
\end{equation}
where $\operatorname{symmod}(\cdot, P)$ maps the sum into $[-P/2, P/2)$.
With $s{=}17$ moduli ($\log_2 P \approx 132.69$ bits), Eq.~\eqref{eq:crt-reconstruct} provides full 62--63-bit integer scaling headroom per operand to certify double-precision accuracy across long or wide-range inner products without the $O(s^2)$ slice cross-terms of positional Ozaki-I \cite{ozaki2012errorfree,ootomo2024dgemm}.

In existing \gls{crt}-based Ozaki-II implementations such as GEMMul8, the inner \gls{int8} multiplications run on Tensor Cores and the modulo split uses \gls{int32} units, whereas Stage~1 (scaling and quantization) and Stage~4 (\gls{crt} summation, modular reduction, and rescaling) execute on native \gls{fp64} cores (\Cref{fig:motivation}(a)).
On \glspl{gpu} with 1:64 \gls{fp64} provisioning, Stage~1 and Stage~4 grow into a measurable fraction of runtime as the Tensor Core stage speeds up; on accelerators without \gls{fp64} hardware, that execution mapping cannot run on-device at all.

\subsection{Empirical Bottlenecks on Real Scientific Sparse Matrices}
\label{sec:bg-motiv}

\Cref{fig:motivation}(b) measures execution time and workspace memory on RTX~5090 for the structural finite-element matrix \texttt{olafu} ($M{=}K{=}\num{16146}$, \num{1015156} nonzeros, 99.61\% zeros) padded to $\Nrhs{=}\num{16384}$ columns ($N_u{=}\num{16146}$ effective columns for throughput accounting), where every plotted configuration stays within $\errF \le \num{2e-15}$ against a single \texttt{DGEMM} call.
Dense emulators pay heavily for zeros: GEMMul8 ($s{=}17$, \texttt{fast=1}) requires \SI{\MetricOlafuGemmulMs}{\milli\second} and \SI{\MetricOlafuGemmulGb}{\giga\byte} of workspace to materialize dense residue planes, while \texttt{cuBLASLt} fixed-point \gls{fp64} emulation (\texttt{CUBLAS\_COMPUTE\_64F\_EMULATED\_FIXEDPOINT}) reports an expanded 82-bit mantissa budget on \texttt{olafu} and runs in \SI{\MetricOlafuCublasltMs}{\milli\second} with \SI{\MetricOlafuCublasltGb}{\giga\byte} of workspace.
At the same $s{=}17$ modulus count, packing only active $16\times16$ tiles (\texttt{PAIR16}) lets \SysName{} finish the same product in \SI{\MetricOlafuOursMs}{\milli\second} (\MetricOlafuOursTflops{} dense-equivalent TFLOP/s counting $2M^2 N_u$ operations, or \MetricOlafuOursSparseGflops{} sparse GFLOP/s counting $2\nnz N_u$ operations) using \SI{\MetricOlafuOursGb}{\giga\byte} of workspace, \MetricOlafuMemReduce{}$\times$ smaller than GEMMul8 ($s{=}17$).

Native \gls{fp64} sparse libraries avoid workspace inflation but remain limited by 1:64 \gls{fp64} throughput.
Excluding sparse format conversion and library-side storage of $A$, default \texttt{cuSPARSE} \gls{csr} takes \SI{\MetricOlafuCsrMs}{\milli\second} and \texttt{cuSPARSE} \gls{bsr}16 takes \SI{\MetricOlafuBsrMs}{\milli\second} on \texttt{olafu}, leaving \SysName{} ($s{=}17$) \MetricOlafuCsrRatio{}$\times$ faster than default \gls{csr} and \MetricOlafuBsrRatio{}$\times$ faster than \gls{bsr}16 on RTX~5090.

Offloading Stage~1 and Stage~4 to the host \gls{cpu} instead shifts device-resident solves into an interconnect bottleneck because moving $s$ \gls{int8} residue planes adds two host round trips of $(s/8)$-expanded operand volume over \gls{pcie} ($1.875\times$ at $s{=}15$, rising to $2.125\times$ at $s{=}17$).
In \Cref{fig:motivation}(c) on device-resident \texttt{olafu} at $\Nrhs{=}4096$ ($s{=}15$), the pinned-memory OpenMP offload implementation ($\min(3, N/w)$ streams on 192 EPYC cores over \gls{pcie}~5.0 at \SI{56.6}{\giga\byte\per\second}) takes \SI{70.87}{\milli\second}, versus \SI{5.89}{\milli\second} ($12.03\times$) for the paired on-device baseline in the same offload benchmark.
In the separate pre/post-processing benchmark on the same matrix, \texttt{cuSPARSE} \gls{csr} takes \SI{22.80}{\milli\second}, native \gls{fp64} pre/post-processing takes \SI{6.55}{\milli\second}, and on-device zero-\gls{fp64} integer execution takes \SI{6.19}{\milli\second} (cross-benchmark ratio $11.5\times$ vs.\ offload).
Moving pre- and post-processing onto integer units therefore both eliminates native \gls{fp64} instructions from the core kernels and reduces device-resident latency even on 1:64 \gls{fp64} \glspl{gpu}.

\section{System Overview}
\label{sec:overview}

\Cref{fig:overview} shows the execution flow of \SysName{}.
Given a sparse \gls{fp64} matrix $A$ (in dense/blocked layout or native \gls{csr} form) and a dense multi-\gls{rhs} matrix $B$, the entire emulation datapath—bit analysis, quantization, sparse \gls{int8} Tensor Core execution, integer overflow accumulation, 192-bit \gls{crt} reconstruction, and directed-rounding \gls{fp32} column certification—executes with zero native \gls{fp64} instructions.
When \CsrName{} bypasses ultra-sparse or narrow inputs, or when the certificate flags uncertified columns (or non-finite/$B$-underflow conditions trigger full-matrix recomputation), \SysName{} delegates the required work to native \texttt{cuBLAS}/\texttt{cuSPARSE} on \glspl{gpu} with \gls{fp64} units, or to host OpenMP \texttt{long double} accumulation in strict zero-\gls{fp64} builds (\texttt{STRICT\_ZERO\_FP64=1}).

\begin{figure*}[t]
  \centering
  \includegraphics[width=\textwidth]{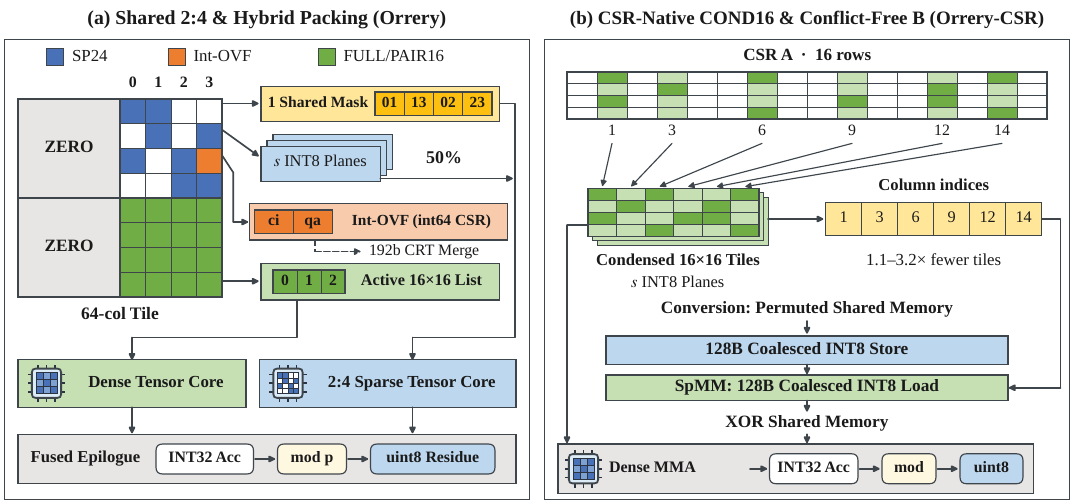}
  \caption{Sparse data layouts and \acrshort{int8} Tensor Core execution paths in \SysName{}. (a) In the hybrid dense/block path, 64-column tiles classify $64\times64$ or $256\times64$ blocks into \texttt{ZERO}, 2:4 sparse (\texttt{SP24}), and dense (\texttt{FULL}) regions, while block-sparse inputs route instead to compact active $16\times16$ tile lists (\texttt{PAIR16}); all $s$ \texttt{SP24} residue planes share one 2:4 metadata mask while excess entries in overfull \texttt{SP24} quartets spill to a compact \texttt{int64} \acrshort{csr} buffer (\texttt{Int-OVF}) that merges inside the 192-bit \acrshort{crt} before rounding. (b) In \CsrName{}, 16-row \acrshort{csr} strips condense active columns into packed $16\times16$ tiles while a separate $B$ conversion kernel stores coalesced packed residues that the \acrshort{spmm} kernel reloads into XOR-permuted shared memory. Both custom sparse paths fuse modulo reduction directly into a \texttt{uint8} epilogue.}
  \label{fig:layouts}
\end{figure*}

Execution follows four stages (\Cref{fig:overview}):
\begin{enumerate}
  \item \textbf{Zero-\gls{fp64} Bit Analysis and Structure Routing (\Cref{sec:design-guard}).}
  Input format selects either the dense/block engine or \CsrName{}.
  Inside each backend, bit-level kernels unpack 64-bit IEEE-754 words via integer shifts and masks to compute per-row/column scale exponents and sparsity statistics, selecting dense/block packing modes or bypassing \CsrName{} below 6.5 nonzeros per row or $\Nrhs < 64$.

  \item \textbf{Structure-Aware Residue Packing and Tensor Core Execution (\Cref{sec:design-pack,sec:design-csr}).}
  On the dense/block path, 64-column tiles classify $64\times64$ or $256\times64$ blocks into \texttt{ZERO}, 2:4 sparse (\texttt{SP24}), or dense (\texttt{FULL}) regions, while block-structured matrices select compact active $16\times16$ tile lists (\texttt{PAIR16}); all $s$ \texttt{SP24} residue planes share one 2:4 mask while overflowing \texttt{SP24} quartets are stored once as quantized \texttt{int64} \gls{csr} entries (\texttt{Int-OVF}, inset~1).
  On \CsrName{}, 16-row strips condense active columns into packed $16\times16$ \gls{int8} tiles paired with bank-conflict-free staging for $B$.
  All custom sparse Tensor Core kernels fuse modulo reduction into a register epilogue writing 1-byte \texttt{uint8} residues instead of 4-byte \gls{int32} accumulators ($4\times$ smaller residue writeback); \textup{Dense} mode instead invokes \texttt{cuBLASLt} \gls{int8} \gls{gemm} followed by a separate dense modulo-reduction kernel.

  \item \textbf{Coalesced Integer Overflow and 192-Bit Single-Rounding \gls{crt} (\Cref{sec:design-zerofp64}).}
  When \texttt{Int-OVF} is active, \SysName{} reuses the spent $B$ residue planes to hold transposed quantized $B$ columns and row-strips of exact 192-bit overflow sums, requiring zero additional peak workspace.
  Each output thread multiplies \texttt{uint8} residues by constant-memory \gls{crt} weights into a 192-bit accumulator, reduces modulo $P$ via a branch-free 14-step shift-and-subtract loop, adds the signed 192-bit overflow sum directly before rounding, and packs the result with a single \gls{rne} rounding into an IEEE-754 \gls{fp64} word (inset~2).

  \item \textbf{Directed-Rounding Column Certificate and Selective Retry (\Cref{sec:design-guard}).}
  A single-pass verifier using directed-rounding \gls{fp32} arithmetic compares an upward-rounded column error bound against a downward-rounded output column norm (inset~3), proving $\relL < \num{2e-15}$ on every passing column.
  Certificate-only failures compact and recompute only the failing columns in the spent workspace pool (or the full matrix if every column fails) without disturbing certified columns, whereas non-finite inputs or outputs and active nonzero $B$-entry underflow fall back matrix-wide.
\end{enumerate}

Across these stages, every \gls{int8} residue plane inherits the same sparse structure, and tiling along $\Nrhs$ caps the size of the per-panel residue and overflow buffers while keeping peak memory bounded.

\section{Proposed Design}
\label{sec:design}

\subsection{Structure-Aware Sparse Packing and Shared 2:4 Metadata}
\label{sec:design-pack}

Treating a sparse matrix $A$ as dense in Ozaki-II wastes both Tensor Core cycles and residue memory on zeros, whereas invoking a generic 2:4 sparse library such as \texttt{cuSPARSELt} independently per residue plane replicates the 2:4 metadata $s$ times and repeats kernel setup for each modulus.
\SysName{} avoids both costs through a simple property of modular splitting: whenever $A_{ik} = 0$, the scaled integer satisfies $\hat{A}_{ik} = 0$ and thus $A^{(r)}_{ik} = 0$ across every residue plane $r \in \{1,\dots,s\}$.
One structural mask therefore covers every residue plane even if a nonzero entry happens to vanish modulo a particular $p_r$.

\Cref{fig:layouts}(a) shows how \SysName{} partitions $A$ into 64-column $K$-tiles matching the native 2:4 sparse \gls{int8} Tensor Core tile width.
During a single structural scan over $A$, each $64\times64$ block is classified as empty (\texttt{ZERO}), dense (\texttt{FULL}, when quartet overflow exceeds 122 entries), or 2:4-compatible (\texttt{SP24}, otherwise); $256\times64$ tiles use an analogous 491-entry overflow threshold.
In compact \texttt{PAIR16} mode, empty tiles are omitted from both storage and computation.
In hybrid modes containing \texttt{SP24} blocks, \texttt{ZERO} tiles skip Tensor Core compute while reserving the $sZ/2$-byte compressed residue array and $Z/8$-byte metadata array across the padded area $Z = M_{\mathrm{pad}}K_{\mathrm{pad}}$.
For \texttt{SP24} blocks, every four-element quartet along $K$ encodes up to two nonzero column positions (2 bits each) into a single shared metadata mask, such as \texttt{[01|13|02|23]} across the four rows of the blue quadrant in \Cref{fig:layouts}(a), reused across all $s$ compressed \gls{int8} planes.
Sharing that mask cuts metadata memory by $s\times$ ($14$--$17\times$ for $s \in \{14, 15, 17\}$).

Even at 85--90\% global sparsity, scientific matrices contain quartets with three or four nonzeros.
Inside \texttt{SP24} tiles (\textup{Pure-2:4}, \textup{Hybrid-64}, and \textup{Hybrid-256}), \SysName{} packs the two largest-magnitude entries of each overfull quartet into the 2:4 \gls{int8} planes and stores the remaining one or two quantized \texttt{int64} entries in a compact \gls{csr} overflow buffer (\texttt{Int-OVF}, orange cell in \Cref{fig:layouts}(a)), whereas \texttt{FULL} tiles ($64\times64$ or $256\times64$) absorb high-overflow blocks densely without spillover.
When dense nodal blocks dominate a matrix, the router instead gathers occupied $16\times16$ sub-tiles into a compact active list (\texttt{PAIR16}) for dense \gls{int8} Tensor Cores, storing zero bytes for empty blocks and requiring no overflow list.
All custom sparse Tensor Core kernels (\texttt{PAIR16}, \texttt{SP24}, and the hybrid modes) fuse modulo reduction into a register epilogue that writes 1-byte \texttt{uint8} residues instead of 4-byte \gls{int32} accumulators; \textup{Dense} mode runs \texttt{cuBLASLt} \gls{int8} \gls{gemm} into an \gls{int32} buffer followed by a separate dense modulo-reduction kernel.
Combined with compact active-$A$ storage, buffer reuse, and $\Nrhs$-dimension tiling ($N_{\mathrm{tile}} \le 8192$), peak workspace drops by $3.3$--$6.0\times$ on \texttt{PAIR16} matrices ($2.04\times$ on \texttt{exdata\_1}) relative to GEMMul8 at the same $s{=}17$ modulus count.

\subsection{CSR-Native Multi-RHS Condensation and Bank-Conflict-Free Access}
\label{sec:design-csr}

When matrix order reaches \num{20000}--\num{150000} rows, scanning a dense 2-D representation of $A$ becomes impractical.
For large irregular matrices stored in \gls{csr} format, \SysName{} dispatches to \CsrName{} (\Cref{fig:layouts}(b)), which reads the compressed row pointers directly without allocating a dense copy of $A$.

\CsrName{} groups rows of $A$ into 16-row horizontal strips aligned to the $M{=}16$ Tensor Core tile height.
Within each strip, \texttt{COND16} deduplicates active column indices across all 16 rows via CUB radix sort, mark, and inclusive prefix sum (using an exclusive scan for strip offsets), then packs those columns into contiguous $16\times16$ dense \gls{int8} tiles across all $s$ residue planes paired with a compact column-index array holding original column coordinates (\Cref{fig:layouts}(b), top).
Because finite-element meshes and banded stencils share active columns across adjacent rows, strip condensation reduces the active column-tile count by $1.1$--$3.2\times$ relative to fixed 16-column blocking (\texttt{FIXED16}).
Condensed tiles still contain explicit zeros wherever rows inside a strip do not share every active column.
Automatic routing selects \texttt{COND16} whenever the matrix meets both the degree and width criteria ($\ge 6.5$ nonzeros per row and $\Nrhs \ge 64$), bypassing to fallback execution below either threshold; \texttt{FIXED16} remains available as a standalone fixed-block mode.

To keep irregular column gathers from fragmenting memory accesses on $B$, \CsrName{} splits quantization and sparse multiplication across two bank-conflict-free staging steps (\Cref{fig:layouts}(b), bottom).
First, a conversion kernel loads column-major \gls{fp64} tiles of $B$, quantizes entries into \gls{int8} residues, and transposes them through permuted shared memory so each warp issues coalesced 128-byte global stores along the 128-column right-hand-side panel (or two 64-byte row segments per warp on the 64-column panel when $\Nrhs \le 64$).
Second, the \gls{spmm} kernel indexes packed residue rows via the strip column indices, streams contiguous 128-byte segments into XOR-permuted shared memory to eliminate bank conflicts during matrix-fragment loads, and feeds dense integer matrix multiply--accumulate (MMA) instructions into the fused \texttt{uint8} modulo epilogue.

\subsection{Zero-FP64 Arithmetic and Single-Rounding Integer Overflow}
\label{sec:design-zerofp64}

Eliminating native \gls{fp64} instructions across the entire emulation datapath requires replacing three stages with exact integer arithmetic: (1)~IEEE-754 exponent extraction and integer quantization, (2)~coalesced integer accumulation of 2:4 overflow entries, and (3)~192-bit \gls{crt} reconstruction with single IEEE-754 rounding.

\subsubsection{Bit-Exact IEEE-754 Integer Quantization}
Each 64-bit IEEE-754 normal value $x$ has raw bit fields $(s_x, e_x, m_x)$ representing $(-1)^{s_x}\,(2^{52} + m_x)\,2^{e_x - 1075}$ (subnormals represent $(-1)^{s_x}\,m_x\,2^{-1074}$).
Given an integer shift $\sigma$ from \Cref{sec:design-guard}, \SysName{} computes the \gls{rne}-rounded integer $\hat{x} = \operatorname{round}_{\mathrm{RNE}}(x \cdot 2^{\sigma})$ using 64-bit integer shifts, masks, sticky-bit ORs, and conditional increments, with no floating-point multiply or round instructions.
Centered signed residues for each modulus $p_r$ split the signed 64-bit integer into three 23-bit chunks so every modular reduction executes in 32-bit integer arithmetic.
All bit-unpacking paths handle subnormals, signed zeros, and non-finite inputs ($\mathrm{NaN}/\pm\infty$) deterministically, combining thread-local status bits at warp granularity via \texttt{\_\_reduce\_or\_sync} to avoid global atomic contention.

\subsubsection{Coalesced Integer Overflow Merged Before Rounding (\texttt{Int-OVF})}
Prior floating-point residual designs accumulate overflowing 2:4 entries in native \gls{fp64} or unscaled multi-limb \gls{fp32}, which either reintroduces \gls{fp64} hardware dependence or introduces separate floating-point rounding and narrow exponent-range limits.
Instead, \SysName{} keeps overflow entries in the exact same integer domain as the 2:4 Tensor Core product.
During packing (\texttt{packA}), each overfull entry $A_{ik}$ in an \texttt{SP24} quartet is quantized once under its row shift $\sigma_i$ into a signed \texttt{int64} value $\hat{A}_{ik}$ stored in a compact \gls{csr} array (\texttt{ci}, \texttt{qa}).

After all $s$ residue Tensor Core multiplications complete for a column slab of width $n$, the $s K n$-byte buffer that held the $B$ residue planes is no longer needed ($s \ge 14$).
\SysName{} reuses that spent buffer in place with zero additional peak workspace: a tiled shared-memory kernel (\texttt{transposeQ}) quantizes $B$ under the same column shifts $\tau_j$ into an $8Kn$-byte row-major \texttt{int64} array $Q_B$ at the front of the pool, while the remaining $(s - 8)Kn$ bytes hold a row-strip of 24-byte signed 192-bit overflow sums.
For each row strip, \texttt{intOverflow} reads coalesced 64-wide \texttt{int64} segments from $Q_B$ indexed by \texttt{ci}, computes each exact signed 128-bit product $\hat{A}_{ik}\hat{B}_{kj}$ via \texttt{uint64} multiplication and \texttt{\_\_mul64hi}, sign-extends it into a 192-bit two's-complement accumulator, and passes the strip sums directly to \gls{crt} reconstruction.

\subsubsection{192-Bit Single-Rounding Integer CRT Reconstruction}
In Stage~4, conventional Ozaki-II evaluates $\sum_{r=1}^s W_r C^{(r)}_{ij} \bmod P$ in \gls{fp64} floating point \cite{ozaki2026scheme2,uchino2025scw}, exposing reconstruction to 1:64 \gls{fp64} throttling.
\SysName{} instead accumulates the exact integer linear combination in a 192-bit three-limb register accumulator $(h_2, h_1, h_0)$ (\Cref{fig:overview}, inset~2).
For up to $s{=}17$ moduli, each constant weight $W_r < P < 2^{133}$ resides in \texttt{\_\_constant\_\_} memory.
Because each multiplier is at most two summed \texttt{uint8} residues ($b \le 510$ when \textup{Dual-2:4} merges primary and secondary planes), \SysName{} forms $W_r \cdot b$ via 32-bit widening multiply-add operations with explicit carry propagation across the limbs of $W_r$, avoiding compiler-emulated 128-bit arithmetic and register spills across both CUDA~12.8 and CUDA~13.0.

Since $s \cdot 510 \le 8670 < 2^{14}$, exact reduction modulo $P$ completes in a fixed 14-step branch-free shift-and-subtract loop followed by signed centering into $[-P/2, P/2)$.
Whenever \texttt{Int-OVF} is active, the centered 192-bit \gls{crt} integer adds the signed 192-bit overflow sum in exact two's-complement arithmetic before any floating-point conversion.
Finally, \SysName{} locates the leading set bit with \texttt{\_\_clzll}, applies a single IEEE-754 \gls{rne} rounding directly to normal or subnormal significand precision with exact sticky-bit tracking, adds the integer exponent offset $(-\sigma_i - \tau_j)$, and packs $(s_c, e_c, m_c)$ directly into a 64-bit IEEE-754 word.
Because the 2:4 and overflow terms share identical $(\sigma_i, \tau_j)$ quantization and undergo only one rounding after exact 192-bit integer summation, \textup{Pure-2:4} + \texttt{Int-OVF} produces bit-identical floating-point outputs to dense Ozaki-II on the same scaled integers, with no floating-point residual truncation or exponent-range gaps.

\begin{table*}[t]
  \centering
  \caption{\normalfont Experimental \acrshort{gpu} and Host Platforms Spanning Three Microarchitecture Generations and a \MetricPcieSpan{}$\times$ \acrshort{pcie} Bandwidth Range.}
  \label{tab:platforms}
  {\footnotesize
  \begin{tblr}{
    width = \textwidth,
    colspec = {X[1.35,l] X[1.0,l] c X[1.25,l] c c},
    row{1} = {font=\bfseries},
    hline{1,Z} = {0.8pt},
    hline{2} = {0.5pt},
    colsep = 3.5pt,
  }
    GPU (Architecture) & Mem / TDP & FP64 Ratio & Host CPU (Threads) & Meas.\ PCIe H2D / D2H & CUDA / Driver \\
    RTX~5090 (\texttt{sm\_120a}, Blackwell) & \SI{32}{\giga\byte} GDDR7 / \SI{575}{\watt} & 1:64 & 2$\times$ EPYC 9684X (192C/384T) & 56.56 / \SI{56.38}{\giga\byte\per\second} & 13.0 / 580.126 \\
    RTX~4090 (\texttt{sm\_89}, Ada Lovelace) & \SI{24}{\giga\byte} GDDR6X / \SI{450}{\watt} & 1:64 & Core i7-13700KF (24T) & 1.69 / \SI{1.70}{\giga\byte\per\second} & 13.0 rt / 580.173 \\
    RTX~3090~Ti (\texttt{sm\_86}, Ampere) & \SI{24}{\giga\byte} GDDR6X / \SI{450}{\watt} & 1:64 & Core i9-12900K (24T) & 7.47 / \SI{8.53}{\giga\byte\per\second} & 12.8 / 570.211 \\
  \end{tblr}
  \par\smallskip TDP = thermal design power; H2D/D2H = host-to-device / device-to-host; rt = runtime.
  }
\end{table*}

\subsection{Scaling, Directed-Rounding Certificate, and Architecture-Aware Routing}
\label{sec:design-guard}

Scientific sparse matrices frequently mix entries differing by $10^{10}$ to $10^{40}$ within a single row (for instance, penalty terms in \texttt{ct20stif} or weak off-diagonal couplings in \texttt{cant} and \texttt{nasasrb}).
\SysName{} combines degree-aware integer scaling with a directed-rounding per-column error certificate, selective column recomputation, and architecture-calibrated routing.

\subsubsection{Degree-Balanced Row--Column Scaling}
Given a target integer budget $G$ and positive norm bound $x$, let $f(G, x) = \lfloor \log_2(G / x) \rfloor$.
Both engines assign per-row and per-column integer shifts $(\sigma_i, \tau_j) = (f(G_A, a_i), f(G_B, b_j))$ and map zero-norm rows or columns directly to zero residues; column norms of $B$ scan only rows $k$ of $B$ matching nonempty columns $k$ of $A$.
Let $G_A^{\max} = 2^{63} - 2^{20}$ and $G_B^{\max} = 2^{62}$.
At our primary certified configuration $s{=}17$ ($\log_2 P \approx 132.69$ bits), both budgets fit comfortably inside the centered product range $[-P/2, P/2)$ for every row up to \num{131071} nonzeros—and for any subset sum of a row such as a 2:4 primary or overflow split—while at $s \in \{14, 15\}$, capping the unrounded product at $U = \lfloor 0.49 P \rfloor$ reserves $0.01 P$ of rounding headroom below $P/2$:
\begin{itemize}
  \item \textbf{H\"older $L_1 \times L_\infty$ scaling (\texttt{PAIR16} and \CsrName{}):}
  Each nonempty row $i$ computes a conservative integer $L_1$ upper bound $a_i \ge \sum_k |A_{ik}|$ normalized to its leading exponent, paired with $b_j = \max_k |B_{kj}|$, bounding post-rounding integer inner products by $(G_A + d_i/2)(G_B + 1/2)$.
  At $s{=}17$, both backends set $(G_A, G_B) = (G_A^{\max}, G_B^{\max})$; for $s \le 15$, budgets balance $U$ using clamped average degree $\bar{d} = \operatorname{clamp}(\nnz/M_{\mathrm{eff}}, 1, 256)$ ($M_{\mathrm{eff}}$ equals nonempty rows in \CsrName{} and padded rows $M_{\mathrm{pad}}$ in \texttt{PAIR16}) via $G_A = \min(G_A^{\max}, \lfloor\sqrt{U\bar{d}}\rfloor)$ and $G_B = \min(G_B^{\max}, \lfloor U/G_A \rfloor)$.

  \item \textbf{$L_2 \times L_2$ scaling (\textup{Pure-2:4}, \textup{Dual-2:4}, \textup{Hybrid}, and \textup{Dense} \cite{kawakami2026scaling}):}
  Upward-rounded integer $L_2$ norm bounds on each row of $A$ and active column of $B$ bound post-rounding integer products (and subset sums) by $(G_A + \sqrt{d_i}/2)(G_B + \sqrt{K}/2)$ via Cauchy--Schwarz, using $G_B = \min(G_B^{\max}, \lfloor\sqrt{U}\rfloor)$ and $G_A = G_A^{\max}$ at $s{=}17$ ($G_A = G_B$ for $s \le 15$).
\end{itemize}

\subsubsection{Directed-Rounding Column Error Certificate and Selective Retry}
Let $\tilde{A}_{ik} = 2^{-\sigma_i}\hat{A}_{ik}$ and $\tilde{B}_{kj} = 2^{-\tau_j}\hat{B}_{kj}$ denote the scaled quantized operands, with exact dyadic quantization residuals $\Delta A_{ik} = A_{ik} - \tilde{A}_{ik}$ and $\Delta B_{kj} = B_{kj} - \tilde{B}_{kj}$.
Before the final IEEE-754 output rounding, exact integer \gls{crt} plus \texttt{Int-OVF} produces $\tilde{C}_{ij} = (\tilde{A}\tilde{B})_{ij} = 2^{-\sigma_i-\tau_j}(Q_C)_{ij}$, so H\"older's inequality bounds every entrywise quantization error by
\begin{equation}
\begin{aligned}
  |C_{ij} - \tilde{C}_{ij}|
  &= \left|\sum_{k} \bigl(\Delta A_{ik} B_{kj} + \tilde{A}_{ik}\Delta B_{kj}\bigr)\right| \\
  &\le \|\Delta A_i\|_1 \|B_j\|_\infty + \|\tilde{A}_i\|_1 \|\Delta B_j\|_\infty
  =: U_{ij}.
\end{aligned}
  \label{eq:cert-entry}
\end{equation}
In \SysName{}, all certificate arithmetic uses 24-bit significands with integer exponents ($m \cdot 2^{e-23}$) and hardware \gls{fp32} directed rounding (\texttt{\_\_fadd\_ru}/\texttt{\_\_fmul\_ru} upward, \texttt{\_\_fadd\_rd}/\texttt{\_\_fmul\_rd} downward), issuing zero \gls{fp64} instructions.
One warp per row (\texttt{prepareRowBounds}) accumulates upward-rounded bounds on $\|\Delta A_i\|_1$ and $\|\tilde{A}_i\|_1$; one block per column (\texttt{analyzeColumnBounds}) extracts exact active-row maxima $\|B_j\|_\infty$ and $\|\Delta B_j\|_\infty$.
After Stage~4 \gls{crt} packing produces the \gls{rne}-rounded output $\hat{C}$, \texttt{checkFinalColGuard} scans each column $j$ of $\hat{C}$, accumulates an upward-rounded squared error bound $\overline{\|U_j\|_2^2}$ and a downward-rounded squared output norm $\underline{\|\hat{C}_j\|_2^2}$, and certifies column $j$ when
\begin{equation}
  \overline{\|U_j\|_2^2} \le \underline{t^2 \|\hat{C}_j\|_2^2},
  \quad t = \texttt{0x854e79}\cdot 2^{-72} \approx \num{1.85e-15},
  \label{eq:cert-col}
\end{equation}
provided column $j$ is finite and Stage~4 packing flags no inexact subnormal or round-to-zero truncation (i.e., every nonzero $\tilde{C}_{ij}$ whose packed magnitude falls below $2^{-1022}$ rounds with zero dropped low bits).

\begin{proposition}[Column-Wise Certified Relative Error]
\label{prop:cert}
If a finite column $\hat{C}_j$ satisfies Eq.~\eqref{eq:cert-col} and exact subnormal/round-to-zero packing, then either $\hat{C}_j = 0$ and $C_j = 0$ exactly, or $\|C_j\|_2 > 0$ and
\begin{equation}
  \frac{\|C_j - \hat{C}_j\|_2}{\|C_j\|_2}
  \le \frac{t + u}{1 - t - u}
  < \num{1.962e-15} < \num{2e-15},
  \label{eq:cert-bound}
\end{equation}
where $u = 2^{-53}$ is the \gls{fp64} unit roundoff.
\end{proposition}
\begin{proof}
Exact subnormal and round-to-zero packing ensures $|\tilde{C}_{ij} - \hat{C}_{ij}| \le u|\hat{C}_{ij}|$ for every entry $i$ (exact zero whenever $|\hat{C}_{ij}| < 2^{-1022}$, and at most half an \gls{fp64} \textup{ulp} on normal outputs), so $\|\tilde{C}_j - \hat{C}_j\|_2 \le u\|\hat{C}_j\|_2$.
Directed rounding guarantees $\|C_j - \tilde{C}_j\|_2 \le \|U_j\|_2 \le (\overline{\|U_j\|_2^2})^{1/2} \le t\,(\underline{\|\hat{C}_j\|_2^2})^{1/2} \le t\|\hat{C}_j\|_2$, so the triangle inequality gives $\|C_j - \hat{C}_j\|_2 \le (t+u)\|\hat{C}_j\|_2$.
If $\hat{C}_j = 0$, this implies $\|C_j\|_2 = 0$ and hence $C_j = \hat{C}_j = 0$; otherwise $\|\hat{C}_j\|_2 > 0$ and the reverse triangle inequality gives $\|C_j\|_2 \ge (1 - t - u)\|\hat{C}_j\|_2 > 0$, yielding Eq.~\eqref{eq:cert-bound}.
\end{proof}

Fallback scope depends on the triggering condition.
Non-finite inputs or outputs and active nonzero entries of $B$ that quantize to zero (\emph{$B$-underflow}) invoke full-matrix fallback.
When only certificate or subnormal-packing checks fail, \SysName{} records a per-column bitmask (\texttt{colBad}) and calls \texttt{retryColumns} to compact and recompute only the failing columns in the spent workspace pool (falling back matrix-wide only if every column fails), using \texttt{cuBLAS}/\texttt{cuSPARSE} on 1:64 \gls{fp64} \glspl{gpu} or host OpenMP \texttt{long double} under \texttt{STRICT\_ZERO\_FP64=1}, while preserving all certified columns untouched.
Retried columns take their accuracy directly from the fallback solver rather than re-running Eq.~\eqref{eq:cert-col}.

\begin{algorithm}[t]
\footnotesize
\DontPrintSemicolon
\caption{Structure-Aware Dense/Block Routing Policy}
\label{alg:router}
\KwIn{Padded area $Z=M_{\mathrm{pad}}K_{\mathrm{pad}}$; unpadded zero fraction $\rho_0 = 1 - \nnz/(MK)$; small-entry dominance indicator $\beta_{\mathrm{low}}$ (true if any row's nonempty bottom-half squared-norm exponent is at least its full-row exponent minus 40) and skewed-quartet count $\mathrm{skew}$ (4-nonzero quartets with $|x_{(2)}| / |x_{(3)}| > 4096$); active $16\times16$ occupancy $l_{16}$; nonempty $64\times64$ occupancy $l_{64}$; full/empty $h\times64$ tile counts $F_h, Z_h$ out of $T_h = Z/(64h)$ (a $64\times64$ tile is \texttt{FULL} if overflow $>122$; $256\times64$ if $>491$); overflow counts $O_{\mathrm{tot}}$ (all quartets) and $O_{64}$ (\texttt{SP24} $64\times64$ tiles); width $n=\Nrhs$; \acrshort{sm} generation.}
\If{$\neg\beta_{\mathrm{low}}$ \textbf{and} $\mathrm{skew} > 0.20\,Z$}{
  \Return \textup{Dual-2:4} \CommentSty{// Primary + secondary 2:4 pass ($s$ moduli)}\;
}
\If{$l_{16} = 0$ \textbf{or} $l_{16} < \min(0.38,\; 0.60\,l_{64})$}{
  \Return \texttt{PAIR16} \CommentSty{// Compact active $16\times16$ tiles}\;
}
\If{$l_{64} > 0.90$ \textbf{and} $O_{\mathrm{tot}} > 0$ \textbf{and} ($2O_{64} \ge O_{\mathrm{tot}}$ \textbf{or} $O_{64} > 0.009Z$ \textbf{or} $F_{64} > 0.40\,T_{64}$)}{
  $(a, b) \leftarrow (.735,.785)$ Blackwell, $(.712,.808)$ Ada, $(.790,.867)$ Ampere\;
  $\theta \leftarrow a + (b-a)\operatorname{clip}((n - 512)/3584,\; 0,\; 1)$\;
  \Return \textup{Pure-2:4} if $\rho_0 \ge \theta$, else \textup{Dense}\;
}
\If{$F_{64} = 0$ \textbf{and} $Z_{64} = 0$}{
  \Return \textup{Pure-2:4} \CommentSty{// Uniformly 2:4 layout with \texttt{Int-OVF}}\;
}
\Return \textup{Hybrid-256} if $l_{64} > 0.90$ \textbf{and} $F_{256} < 0.35\,T_{256}$, else \textup{Hybrid-64}\;
\end{algorithm}

\subsubsection{Architecture-Calibrated Routing}
Because the relative throughput of 2:4 sparse \gls{imma}, dense \gls{imma}, and \texttt{Int-OVF} varies across \gls{gpu} generations, \Cref{alg:router} applies a priority routing policy after the structural scan.
Matrices with widespread bimodal intra-row magnitude skew select \textup{Dual-2:4}, which splits each quartet into two shared-scale $s$-modulus 2:4 passes summed directly inside Stage~4 before single rounding (exercised by synthetic skewed tests; none of the nine real SuiteSparse dense matrices trigger it).
When fine-grained $16\times16$ occupancy $l_{16}$ is low relative to coarse $64\times64$ occupancy $l_{64}$, the router selects compact \texttt{PAIR16}.
When coarse tiles are broadly populated ($l_{64} > 0.90$) and overflowing quartets exist, the router compares $\rho_0$ against the width-interpolated per-\gls{sm} cutoff $\theta$ to choose between \textup{Pure-2:4} + \texttt{Int-OVF} and \textup{Dense} mode (as \Cref{sec:eval-ablation} shows, coalesced \texttt{Int-OVF} lowers the empirical break-even below the conservative cutoffs in \Cref{alg:router}).
Mixed block/2:4 matrices select \textup{Hybrid-256} or \textup{Hybrid-64}.

\subsection{Implementation Details and Parameter Selection}
\label{sec:design-impl}

\SysName{} is implemented in C++17 and CUDA across three modules: a shared integer arithmetic, \gls{crt}, and column-certificate core; the hybrid dense/block sparse engine; and the \CsrName{} backend.
We evaluate $s{=}17$ pairwise coprime moduli
\begin{multline*}
  \{256, 255, 253, 251, 247, 241, 239, 233, 229, \\
   227, 223, 211, 199, 197, 193, 191, 181\}
\end{multline*}
as our primary certified configuration ($\log_2 P \approx 132.69$ bits; selected via \texttt{--csr --s 17} for \CsrName{}, while the dense benchmark sweeps $s \in \{14, 15, 17\}$ automatically and \CsrName{} retains $s{=}15$ as its legacy CLI default), dropping $\{191, 181\}$ for $s{=}15$ ($117.61$ bits) and additionally $193$ for $s{=}14$ ($110.02$ bits).

On the Tensor Core datapath, dense tiles issue \texttt{mma.sync.aligned.m16n8k32} and 2:4 sparse tiles issue \texttt{mma.sp::ordered\_metadata} (\texttt{sync.aligned.m16n8k64}, \texttt{s32.s8.s8.s32} operands) across \texttt{sm\_86}, \texttt{sm\_89}, and \texttt{sm\_120a}.
Centered signed residues for odd moduli $p_r \le 255$ lie in $[-127, 127]$ ($|A^{(r)}_{ik} B^{(r)}_{kj}| \le 127^2 = \num{16129}$), so single-pass \gls{int32} accumulation before epilogue reduction avoids signed overflow whenever each row sums at most $\lfloor (2^{31}-1)/127^2 \rfloor = \num{133144}$ nonzero terms (enforced up to \num{131071} nonzeros per row in \CsrName{}; our 27 SuiteSparse matrices have at most \num{1526}).
For $p_r{=}256$, low-byte masking remains exact under non-saturating 32-bit wraparound since $256 \mid 2^{32}$.
Storing \gls{crt} constant tables in \texttt{\_\_constant\_\_} memory and using explicit 32-bit widening multiply-add avoids register spills and compiler code-generation pitfalls across CUDA~12.8 and CUDA~13.0.
Disassembly with \texttt{cuobjdump --dump-sass} verifies zero \gls{fp64} instructions across all \MetricZeroFpSixFourKernels{} core emulation kernel instances in the default build, and across all \MetricStrictZeroKernels{} device kernels with zero exclusions in the strict zero-\gls{fp64} build (\texttt{STRICT\_ZERO\_FP64=1}) on \texttt{sm\_86}, \texttt{sm\_89}, and \texttt{sm\_120a}.

\section{Experimental Methodology}
\label{sec:methodology}

\subsection{Hardware Platforms and Software Stack}
\label{sec:meth-hw}

\begin{figure*}[t]
  \centering
  \includegraphics[width=\textwidth]{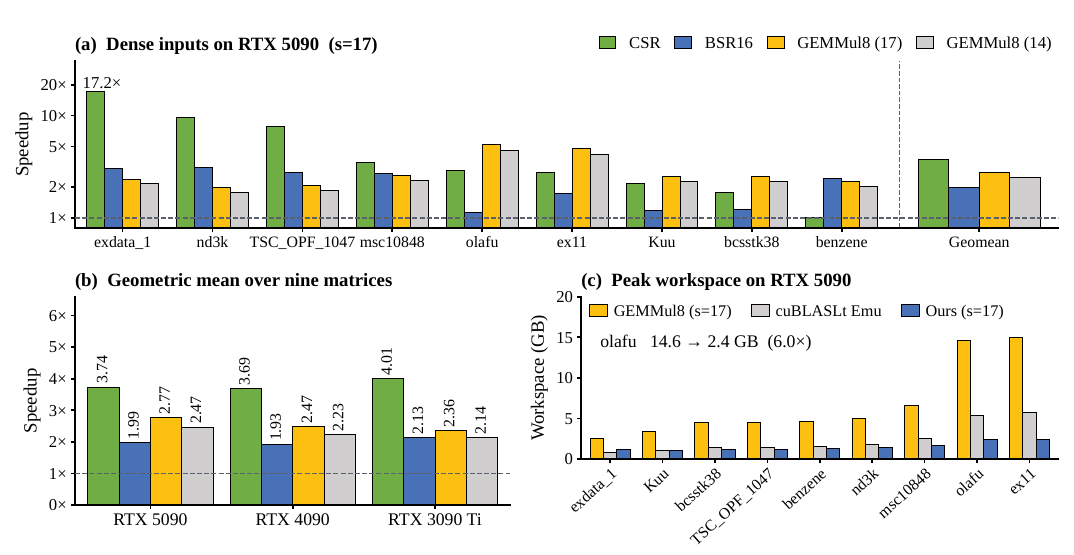}
  \caption{Dense/block performance and workspace memory across nine real SuiteSparse matrices ($s{=}17$, certified zero-\acrshort{fp64} core path). (a) Per-matrix speedup on RTX~5090 against default-algorithm \texttt{cuSPARSE} \acrshort{csr} (no preprocessing), \texttt{cuSPARSE} \acrshort{bsr}16, and GEMMul8 ($s{=}17$, \texttt{fast=1}; $s{=}14$, \texttt{fast=0}). (b) Geometric-mean speedups across RTX~5090, RTX~4090, and RTX~3090~Ti. (c) Peak workspace on RTX~5090 in decimal GB ($10^9$~bytes, excluding input/output operands; library requested scratch vs.\ \SysName{}'s peak workspace allocation), showing $3.3$--$6.0\times$ smaller workspace on \texttt{PAIR16} matrices ($2.0$--$6.0\times$ overall) relative to GEMMul8 at the same $s{=}17$ modulus count.}
  \label{fig:dense-real}
\end{figure*}

\Cref{tab:platforms} lists the three NVIDIA \gls{gpu} platforms spanning Ampere (\texttt{sm\_86}), Ada Lovelace (\texttt{sm\_89}), and Blackwell (\texttt{sm\_120a}).
All three devices provision native \gls{fp64} at 1:64 of single precision alongside dense and 2:4 sparse \gls{int8} Tensor Cores.
For the host-offloading study (\Cref{sec:eval-offload}), the three host links span a \MetricPcieSpan{}$\times$ range in measured unidirectional \gls{pcie} bandwidth, from \SI{1.69}{\giga\byte\per\second} on a bandwidth-limited RTX~4090 slot up to \SI{56.56}{\giga\byte\per\second} on a dual-socket 192-core AMD EPYC \gls{pcie}~5.0 server.
All runs execute at default factory clocks and board power limits.

\subsection{Workloads and Scientific Matrix Suites}
\label{sec:meth-workloads}

All real sparse benchmarks come from the SuiteSparse Matrix Collection \cite{davis2011suitesparse} across structural mechanics, finite-element analysis, quantum chemistry, circuit simulation, optimization, and fluid dynamics.
\Cref{tab:workloads} groups the experiments into four suites drawn from 27 distinct SuiteSparse matrices:
(1)~nine medium-scale real matrices ($M{=}\num{6001}$ to \num{16614}, a subset of the 27) evaluated in dense/block mode with padded square right-hand sides ($\Nrhs{=}M_{\mathrm{pad}}$) for direct comparison with dense \gls{fp64} emulators;
(2)~all 27 large real \gls{csr} matrices from $M{=}\num{6001}$ up to \num{150102} rows (\texttt{G2\_circuit}; the largest matrix routed to \texttt{COND16} is \texttt{cage12} with \num{130228} rows) and up to \num{4007383} nonzeros (\texttt{cant}) across seven multi-\gls{rhs} widths $\Nrhs \in \{64, 128, 256, 512, 1024, 2048, 4096\}$, plus a narrow-width sweep ($\Nrhs \in \{1, 8, 32, 64\}$) on \texttt{olafu} and \texttt{G2\_circuit};
(3)~synthetic $1024\times1024$ exponent-spread matrices generated as $(U - 0.5)\exp(\phi Z)$ with $U \sim \mathcal{U}(0,1)$, $Z \sim \mathcal{N}(0,1)$, and an independent mask retaining $\approx 15\%$ nonzeros in $A$ across three seeds \cite{ozaki2026scheme2}, sweeping $\phi \in \{0, 0.5, 1, 2, 3, 4, 8\}$ for both certified \SysName{} ($s \in \{14, 15, 17\}$) and the earlier unguarded engine revision ($s \in \{15, 17\}$); and
(4)~ablation and offload benchmarks testing shared vs.\ replicated 2:4 metadata ($n{=}8192$), uniform sparsity crossovers ($70$--$95\%$ at $s{=}17$), and paired $s{=}15$ multi-stream \gls{cpu} offloading across ten representative \gls{csr} matrices (a subset of the 27) plus random dense and clustered-block matrices.

\begin{table}[t]
  \centering
  \caption{\normalfont Summary of Evaluation Suites and Problem Dimensions.}
  \label{tab:workloads}
  {\footnotesize
  \begin{tblr}{
    width = \columnwidth,
    colspec = {X[1.4,l] c c c},
    row{1} = {font=\bfseries},
    hline{1,Z} = {0.8pt},
    hline{2} = {0.5pt},
    colsep = 3pt,
  }
    Suite & Matrices & Row Order $M$ & $\Nrhs$ Range \\
    Dense/Block Real$^*$ & 9 & \num{6001}--\num{16614} & $M_{\mathrm{pad}}$ \\
    Large CSR Real & 27 & \num{6001}--\num{150102} & 64--4096 \\
    85\%-Sparse ($\phi$) & 3 seeds & 1024 & 1024 \\
    Ablation \& Offload$^*$ & 10 real + synth & \num{6001}--\num{150102} & 64--8192 \\
  \end{tblr}
  \par\smallskip $^*$Both the 9 dense/block matrices and 10 offload \acrshort{csr} matrices are subsets of the 27 SuiteSparse matrices in \Cref{tab:csr-work}.
  }
\end{table}

\begin{table*}[t]
  \centering
  \caption{\normalfont Per-Matrix RTX~5090 Breakdown on Nine Medium Real SuiteSparse Matrices (\SysName{} $s{=}17$, Certified Zero-\acrshort{fp64} Core Path).}
  \label{tab:dense-breakdown}
  {\footnotesize
  \begin{tblr}{
    width = \textwidth,
    colspec = {X[l] r r l r r r r r r r r r},
    row{1} = {font=\bfseries},
    hline{1,Z} = {0.8pt}, hline{2} = {0.5pt}, colsep = 2pt,
  }
    Matrix & $M$ & $\nnz$ & Route & ms & {Dense-Eq.\\TFLOP/s} & {Sparse\\GFLOP/s} & {Work.\\GB} & CSR & BSR16 & {GEMMul8\\14} & {GEMMul8\\17} & $\errF$ \\
    \texttt{exdata\_1} & \num{6001} & \num{2269501} & \textup{Hybrid-64} & 5.89 & 73.4 & 4627.3 & 1.24 & $17.23\times$ & $3.03\times$ & $2.16\times$ & $2.39\times$ & \num{3.07e-18} \\
    \texttt{Kuu} & \num{7102} & \num{340200} & \texttt{PAIR16} & 8.40 & 85.3 & 575.6 & 1.04 & $2.17\times$ & $1.17\times$ & $2.29\times$ & $2.57\times$ & \num{2.07e-16} \\
    \texttt{bcsstk38}$^\ddagger$ & \num{8032} & \num{355460} & \texttt{PAIR16} & 12.33 & 84.1 & 463.2 & 1.19 & $1.76\times$ & $1.21\times$ & $2.28\times$$^\dagger$ & $2.57\times$ & \num{1.98e-16} \\
    \texttt{TSC\_OPF\_1047} & \num{8140} & \num{2016902} & \texttt{PAIR16} & 15.65 & 68.9 & 2098.2 & 1.25 & $7.84\times$ & $2.77\times$ & $1.85\times$ & $2.07\times$ & \num{1.10e-16} \\
    \texttt{benzene} & \num{8219} & \num{242669} & \texttt{PAIR16} & 15.27 & 72.7 & 261.3 & 1.27 & $1.01\times$ & $2.44\times$ & $2.04\times$ & $2.30\times$ & \num{1.90e-16} \\
    \texttt{nd3k} & \num{9000} & \num{3279690} & \texttt{PAIR16} & 22.75 & 64.1 & 2594.4 & 1.44 & $9.66\times$ & $3.14\times$ & $1.77\times$ & $1.99\times$ & \num{6.40e-16} \\
    \texttt{msc10848} & \num{10848} & \num{1229778} & \texttt{PAIR16} & 28.27 & 90.3 & 943.9 & 1.69 & $3.53\times$ & $2.71\times$ & $2.33\times$$^\dagger$ & $2.62\times$ & \num{9.52e-16} \\
    \texttt{olafu} & \num{16146} & \num{1015156} & \texttt{PAIR16} & 42.50 & 198.1 & 771.3 & 2.41 & $2.90\times$ & $1.14\times$ & $4.62\times$ & $5.20\times$ & \num{2.30e-16} \\
    \texttt{ex11} & \num{16614} & \num{1096948} & \texttt{PAIR16} & 49.33 & 185.9 & 738.9 & 2.49 & $2.78\times$ & $1.72\times$ & $4.20\times$ & $4.74\times$ & \num{2.69e-16} \\
  \end{tblr}
  \par\smallskip
  Speedups equal baseline latency divided by \SysName{} latency; CSR uses \texttt{CUSPARSE\_SPMM\_ALG\_DEFAULT} without preprocessing (see \Cref{fig:csr-multirhs} for best-of-three \texttt{ALG1}--\texttt{ALG3} CSR comparisons at $\Nrhs{=}4096$). GEMMul8 runs \texttt{fast=0} at $s{=}14$ and \texttt{fast=1} at $s{=}17$.
  $^\dagger$At $s{=}14$, GEMMul8 (\texttt{fast=0}) exceeds $\num{2e-15}$ on 2/9 matrices (\texttt{bcsstk38} $\num{2.12e-15}$, \texttt{msc10848} $\num{2.02e-15}$; \texttt{fast=1} fails 8/9).
  $^\ddagger$On \texttt{bcsstk38}, the column certificate selectively retries 11 of \num{8032} columns ($0.14\%$, included in the \SI{12.33}{\milli\second} end-to-end latency); all other 8/9 matrices run with zero retried columns.}
\end{table*}

\subsection{Baselines and Timing Protocol}
\label{sec:meth-baselines}

We evaluate \SysName{} at its primary certified configuration $s{=}17$ (selected via \texttt{--csr --s 17} for \CsrName{} and swept alongside $s \in \{14, 15\}$ in the dense benchmark, plus paired $s{=}15$ pre/post and offload studies) against five baselines:
(1)~\texttt{cuSPARSE} \gls{csr} \gls{fp64} \gls{spmm}, using \texttt{CUSPARSE\_SPMM\_ALG\_DEFAULT} (without \texttt{cusparseSpMM\_preprocess}) on the nine dense/block square matrices and selecting the lowest warm latency among \texttt{ALG1}, \texttt{ALG2}, and \texttt{ALG3} (with \texttt{cusparseSpMM\_preprocess} where supported) per $(\text{GPU}, \text{matrix}, \Nrhs)$ tuple across all 27 \gls{csr} matrices;
(2)~\texttt{cuSPARSE} \gls{bsr}16 \gls{fp64} \gls{spmm} (excluding format conversion);
(3)~GEMMul8 v3.5.8 \cite{uchino2025scw} dense \gls{int8} Ozaki-II at $s{=}14$ (\texttt{fast=0}) and $s{=}17$ (\texttt{fast=1});
(4)~\texttt{cuBLASLt} fixed-point \gls{fp64} emulation \cite{nvidia2025cublasemu} in eager mode (RTX~5090 and RTX~4090 only; unsupported under CUDA~12 on RTX~3090~Ti); and
(5)~a pinned-memory OpenMP \gls{cpu} offload implementation with $\min(3, N/w)$ overlapped streams ($w \mid N$, pre-prepared \texttt{COND16} for \gls{csr}, including \texttt{G2\_circuit}) at each host's optimal thread count (192 on EPYC, 24 on desktops) under device-resident ($D$) and host-resident ($H$) data placement.

The dense/block, multi-\gls{rhs} \gls{csr}, and narrow-\gls{rhs} benchmarks run warm-up iterations followed by host wall-clock timing synchronized via \texttt{cudaDeviceSynchronize} (at least \SI{0.90}{\second} sustained windows on dense/block runs plus minimum iteration counts), while CUDA events record per-stage timings.
The offload benchmark synchronizes each active stream via \texttt{cudaStreamSynchronize} inside the host wall-clock window (calling \texttt{cudaDeviceSynchronize} after stopping the timer), uses CUDA events for inter-stream dependencies, and times isolated per-stage executions with the host clock as well.
Dense-equivalent and sparse throughput count $2M^2 N_u$ and $2\nnz N_u$ operations with $N_u = \min(M, \Nrhs)$.
Dense/block benchmarks pass pre-padded matrices and time end-to-end device execution (analysis through column certification and any selective column retry).
Large \gls{csr} benchmarks separate one-time matrix preparation from repeated steady-state solve latency; \Cref{fig:csr-multirhs}(c) sums one preparation (including \CsrName{} preparation allocation/sorting and \texttt{cuSPARSE} preprocessing) plus warm steady-state solve mean (excluding algorithm search and warm solve-workspace allocation) over $R{=}1$--$30$ solves.
In \Cref{fig:motivation}(c), the \gls{cpu}-offload bar comes from the standalone $s{=}15$ offload benchmark while the three device-side bars come from the pre/post-processing study (all five latencies and both ratios are reported in \Cref{sec:bg-motiv}).

\subsection{Numerical Accuracy and Instruction Verification Protocol}
\label{sec:meth-acc}

We distinguish two complementary accuracy measures: (1)~the per-column mathematical bound of \Cref{prop:cert} ($\relL < \num{2e-15}$ against the exact product $C_j$ on every column passing Eq.~\eqref{eq:cert-col}), and (2)~empirical matrix-wide relative Frobenius error $\errF = \|C_{\mathrm{out}} - C_{\mathrm{ref}}\|_F / \|C_{\mathrm{ref}}\|_F$ of the assembled returned matrix (combining certified columns with any fallback columns) against native \gls{fp64} references on full-scale matrices: a single \texttt{cublasDgemm} call on dense and clustered-block inputs, a single \texttt{cuSPARSE} \gls{fp64} \gls{spmm} call in the automatic-routing \gls{csr} benchmark, and \texttt{cuSPARSE} \gls{fp64} \gls{spmm} tiled in slabs of at most \num{2048} columns in the offload benchmark.
On the 85\%-sparse exponent-spread sweep and cancellation regression tests we compare against IEEE quadruple precision (\texttt{binary128}), while low-byte \gls{crt}, subnormal, and round-to-zero unit tests assert exact expected outputs.
In the standalone $s{=}15$ offload benchmark on \gls{csr} matrices ($\Nrhs{=}4096$, $M \ge \num{6001}$), a stratified \texttt{binary128} elementwise check also evaluates 16 representative rows per matrix across all \num{4096} columns (\num{65536} sampled entries per matrix) against $|(C_{\mathrm{out}})_{ij} - C^{\mathrm{ref}}_{ij}| \le 8u\,(|A||B|)_{ij}$.
To verify the absence of native \gls{fp64} instructions along the emulation datapath, we disassemble compiled binaries on \texttt{sm\_86}, \texttt{sm\_89}, and \texttt{sm\_120a} with \texttt{cuobjdump --dump-sass}, checking all \MetricZeroFpSixFourKernels{} core emulation kernel instances in default builds and all \MetricStrictZeroKernels{} device kernels with zero exclusions in strict zero-\gls{fp64} builds (\texttt{STRICT\_ZERO\_FP64=1}).

\section{Evaluation}
\label{sec:eval}

\subsection{Performance and Workspace Footprint Across Three GPU Generations}
\label{sec:eval-perf}

\subsubsection{Medium-Scale Dense/Block Real Matrices}
\Cref{fig:dense-real} and \Cref{tab:dense-breakdown} evaluate \SysName{} at its primary certified configuration ($s{=}17$) on nine SuiteSparse matrices across RTX~5090, RTX~4090, and RTX~3090~Ti.
Although all nine real matrices contain raw quartets with more than two nonzeros (for example, \num{208812} in \texttt{olafu} and \num{562875} in \texttt{exdata\_1}), structure-aware routing eliminates all overflow spillover on these inputs: eight route to compact \texttt{PAIR16}, while \textup{Hybrid-64} absorbs every overfull quartet of \texttt{exdata\_1} into \texttt{FULL} tiles (leaving 43.6\% of nonempty blocks on \texttt{SP24} and zero \texttt{Int-OVF} entries; \Cref{sec:eval-ablation} evaluates \texttt{Int-OVF} directly on uniformly sparse inputs).

\begin{figure*}[t]
  \centering
  \includegraphics[width=\textwidth]{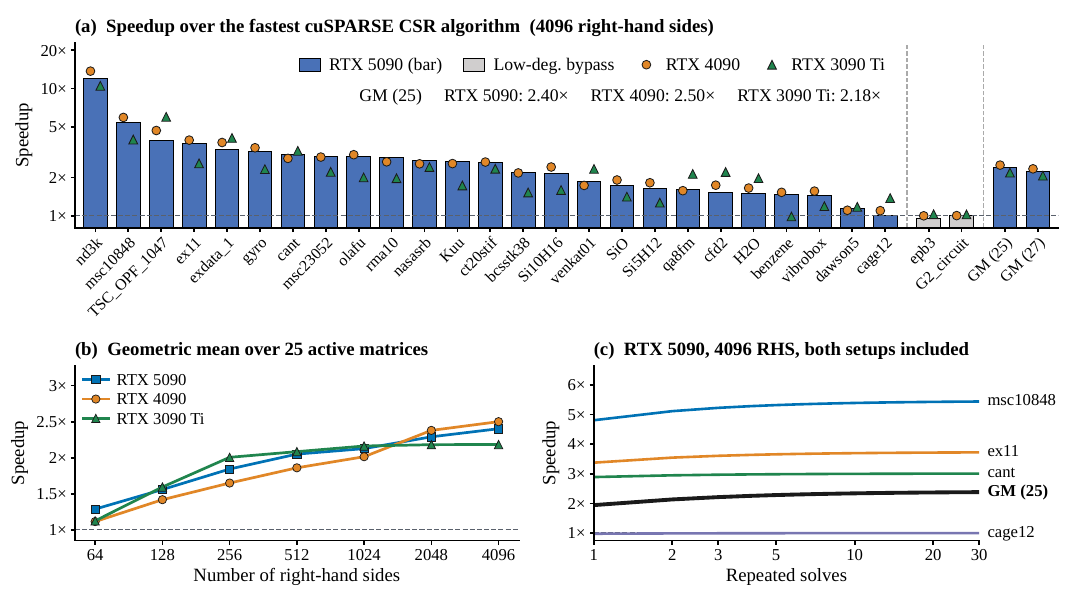}
  \caption{Large-scale \acrshort{csr} multi-\acrshort{rhs} performance across 27 SuiteSparse matrices (up to \num{150102} rows, $s{=}17$). (a) Steady-state speedup over the fastest of \texttt{cuSPARSE} \acrshort{csr} \texttt{ALG1}--\texttt{ALG3} (with preprocessing where supported) at $\Nrhs{=}4096$ across RTX~5090 (bars), RTX~4090 (circles), and RTX~3090~Ti (triangles); \texttt{epb3} and \texttt{G2\_circuit} ($<6.5$ nnz/row) take the native bypass. (b) Geometric-mean steady-state speedup across 25 active matrices from $\Nrhs{=}64$ to $4096$. (c) Estimated cumulative speedup on RTX~5090 combining one preparation with warm steady-state solves over $R{=}1$--$30$ repetitions.}
  \label{fig:csr-multirhs}
\end{figure*}

Skipping empty $16\times16$ tiles while running occupied blocks on \gls{int8} Tensor Cores yields consistent speedups across all three \gls{gpu} generations (\Cref{fig:dense-real}(a)--(b)).
Geometric-mean gains span \MetricDenseCsrGmLow{}--\MetricDenseCsrGmHigh{}$\times$ over default-algorithm \texttt{cuSPARSE} \gls{csr}, \MetricDenseBsrGmLow{}--\MetricDenseBsrGmHigh{}$\times$ over \texttt{cuSPARSE} \gls{bsr}16, and \MetricDenseGemmulGmLow{}--\MetricDenseGemmulGmHigh{}$\times$ over GEMMul8 at the exact same modulus count ($s{=}17$, \texttt{fast=1}), peaking at \MetricDenseCsrMaxBlackwell{}$\times$ vs.\ default \gls{csr} on \texttt{exdata\_1} (\MetricDenseCsrMaxAmpere{}$\times$ on RTX~3090~Ti) and \MetricDenseGemmulMaxBlackwell{}$\times$ vs.\ GEMMul8 on \texttt{olafu} (\MetricOlafuOursTflops{} dense-equivalent TFLOP/s, or \MetricOlafuOursSparseGflops{} sparse GFLOP/s).
In \Cref{tab:dense-breakdown}, the \texttt{cuSPARSE} \gls{csr} column runs default \texttt{CUSPARSE\_SPMM\_ALG\_DEFAULT} without preprocessing on square width $N_u{=}M$ (delivering 268.5~GFLOP/s on \texttt{exdata\_1} and 267.5~GFLOP/s on \texttt{TSC\_OPF\_1047}), whereas the tuned multi-\gls{rhs} benchmark in \Cref{fig:csr-multirhs} selects the fastest of \texttt{ALG1}--\texttt{ALG3} with preprocessing (1226.4 and 733.3~GFLOP/s, where \CsrName{} still runs $3.30$--$4.09\times$ faster on \texttt{exdata\_1} across the three \glspl{gpu}).

Across all 27 dense runs (nine matrices across three \glspl{gpu}), eight of the nine matrices certify every column on the zero-\gls{fp64} datapath (\Cref{prop:cert}) with zero retried columns; only \texttt{bcsstk38} invokes selective column retry on 11 of \num{8032} columns ($0.14\%$), retaining certified integer execution on 99.86\% of the matrix and finishing in \SI{12.33}{\milli\second} on RTX~5090 ($2.57\times$ faster than GEMMul8 $s{=}17$).
Across all 27 assembled outputs, the maximum observed empirical error against single \texttt{DGEMM} is $\errF \approx \num{\MetricDenseMaxRelErr}$ (well below $\num{2e-15}$).
Against GEMMul8 ($s{=}14$, \texttt{fast=0}, which fails $\num{2e-15}$ on 2/9 matrices), \SysName{} ($s{=}17$) averages \MetricDenseGemmulFourteenGmLow{}--\MetricDenseGemmulFourteenGmHigh{}$\times$; against the fastest accuracy-passing GEMMul8 configuration across all tested $(s, \text{fast})$ modes per matrix, geometric-mean speedups are \MetricDenseGemmulBestGmBlackwell{}$\times$ (RTX~5090), \MetricDenseGemmulBestGmAda{}$\times$ (RTX~4090), and \MetricDenseGemmulBestGmAmpere{}$\times$ (RTX~3090~Ti).
Against \texttt{cuBLASLt} eager fixed-point emulation, \SysName{} runs $6.1\times$ (\texttt{nd3k}) to $119.0\times$ (\texttt{olafu}) faster on RTX~5090 and $5.5\times$ (\texttt{TSC\_OPF\_1047}) to $114.7\times$ (\texttt{olafu}) faster on RTX~4090.

Workspace scaling exhibits a parallel gap (\Cref{fig:dense-real}(c), decimal GB excluding input/output operands).
Dense Ozaki-II workspaces grow quadratically with padded matrix order, whereas \SysName{} stores only active tiles and tiles accumulation along $\Nrhs$ with a fused \texttt{uint8} epilogue.
Across the eight \texttt{PAIR16} matrices on RTX~5090 at $s{=}17$, peak workspace drops by $3.3$--$6.0\times$ relative to GEMMul8 ($s{=}17$), from \SI{3.42}{\giga\byte} to \SI{1.04}{\giga\byte} on \texttt{Kuu} ($3.29\times$) and from \SI{14.56}{\giga\byte} and \SI{15.02}{\giga\byte} down to \SI{2.41}{\giga\byte} and \SI{2.49}{\giga\byte} on \texttt{olafu} and \texttt{ex11} (\MetricOlafuMemReduce{}$\times$).
Against \texttt{cuBLASLt} requested scratch, \SysName{} uses $1.05$--$2.3\times$ less workspace across those eight matrices (\SI{5.44}{\giga\byte} and \SI{5.73}{\giga\byte} on \texttt{olafu} and \texttt{ex11}).
On \texttt{exdata\_1} (\textup{Hybrid-64}), \SysName{} uses $2.04\times$ less workspace than GEMMul8 ($s{=}17$) and slightly more than \texttt{cuBLASLt} (\SI{1.24}{\giga\byte} vs.\ \SI{0.82}{\giga\byte}), while running $45.4\times$ faster (\SI{5.89}{\milli\second} vs.\ \SI{267.4}{\milli\second}).

\subsubsection{Large-Scale CSR Multi-RHS Matrices}
\Cref{fig:csr-multirhs} evaluates \CsrName{} (automatic mode, $s{=}17$) on 27 SuiteSparse matrices up to \num{150102} rows across seven widths ($\Nrhs{=}64$ to $4096$) on all three \glspl{gpu}.
Two low-degree meshes below 6.5 nonzeros per row (\texttt{G2\_circuit} and \texttt{epb3}) take the native \texttt{cuSPARSE} bypass (42 of 567 runs).
At $\Nrhs{=}4096$, 74 of the 75 active matrix--GPU pairs run faster in steady state than the fastest tested \texttt{cuSPARSE} \gls{csr} algorithm (25/25 on RTX~5090 and RTX~4090, and 24/25 on RTX~3090~Ti where \texttt{benzene} sits at $0.99\times$), peaking at \MetricCsrActMaxAda{}$\times$ on \texttt{nd3k} (RTX~4090).
Geometric-mean steady-state speedups at $\Nrhs{=}4096$ reach \MetricCsrActGmLow{}--\MetricCsrActGmHigh{}$\times$ over tuned \texttt{cuSPARSE} \gls{csr} across the 25 active matrices (\MetricCsrAllGmLow{}--\MetricCsrAllGmHigh{}$\times$ across all 27 matrices), and \MetricCsrBsrGmBlackwell{}$\times$ (RTX~5090), \MetricCsrBsrGmAda{}$\times$ (RTX~4090), and \MetricCsrBsrGmAmpere{}$\times$ (RTX~3090~Ti) over \texttt{cuSPARSE} \gls{bsr}16 excluding format conversion.

Across all 567 width--matrix--GPU runs, maximum observed empirical error against \texttt{cuSPARSE} \gls{fp64} is $\errF \approx \num{\MetricCsrFourKMaxRelErr}$ at $\Nrhs{=}4096$ and $\num{\MetricCsrMaxRelErr}$ overall.
Twenty-four of the 25 active matrices certify every column with zero retried columns at every width across all three \glspl{gpu}; only \texttt{bcsstk38} invokes selective column retry on 1--5 columns for $\Nrhs \in [128, 4096]$ ($0.12\%$ at $\Nrhs{=}4096$, zero at $\Nrhs{=}64$), keeping its \SI{3.79}{\milli\second} RTX~5090 latency $2.19\times$ faster than tuned \texttt{cuSPARSE}.
In the separate $s{=}15$ strip-condensation offload benchmark on RTX~5090 ($\Nrhs{=}4096$), stratified \texttt{binary128} elementwise checks across 16 sampled rows met the $8u$ criterion on seven of ten \gls{csr} matrices (\texttt{exdata\_1}, \texttt{ct20stif}, and \texttt{G2\_circuit} had isolated elementwise exceedances despite passing global $\errF$).

\begin{table*}[t]
\centering
\caption{\normalfont Square ($M{=}K$) SuiteSparse \acrshort{csr} Inputs and Retained Preparation + Working Buffer Allocations on RTX~5090 ($s{=}17$, $\Nrhs{=}4096$; A: Active, B: Bypassed Under Automatic Routing).}
\label{tab:csr-work}
{\footnotesize
\begin{tblr}{
  width = \textwidth,
  colspec = {X[1.3,l] r r c r X[1.3,l] r r c r},
  row{1} = {font=\bfseries},
  column{5} = {rightsep=10pt},
  column{6} = {leftsep=10pt},
  vline{6} = {0.3pt, gray!50},
  hline{1,Z} = {0.8pt},
  hline{2} = {0.5pt},
  colsep = 2.6pt,
  rowsep = 0.8pt,
}
Matrix & $M$ & $\nnz$ & Auto & Prep + Work (MB) & Matrix & $M$ & $\nnz$ & Auto & Prep + Work (MB) \\
\texttt{G2\_circuit} & \num{150102} & \num{726674} & B & 10.6 + 0.0 & \texttt{epb3} & \num{84617} & \num{463625} & B & 6.6 + 0.0 \\
\texttt{H2O} & \num{67024} & \num{2216736} & A & 436.6 + 4667.7 & \texttt{ex11} & \num{16614} & \num{1096948} & A & 71.0 + 2314.7 \\
\texttt{Kuu} & \num{7102} & \num{340200} & A & 19.2 + 989.4 & \texttt{exdata\_1} & \num{6001} & \num{2269501} & A & 71.4 + 836.9 \\
\texttt{Si10H16} & \num{17077} & \num{875923} & A & 126.8 + 2379.2 & \texttt{gyro} & \num{17361} & \num{1021159} & A & 75.7 + 2419.1 \\
\texttt{Si5H12} & \num{19896} & \num{738598} & A & 135.4 + 2771.6 & \texttt{msc10848} & \num{10848} & \num{1229778} & A & 68.6 + 1510.9 \\
\texttt{SiO} & \num{33401} & \num{1317655} & A & 227.1 + 4652.4 & \texttt{msc23052} & \num{23052} & \num{1142686} & A & 73.8 + 3210.9 \\
\texttt{TSC\_OPF\_1047} & \num{8140} & \num{2016902} & A & 72.3 + 1134.1 & \texttt{nasasrb} & \num{54870} & \num{2677324} & A & 160.5 + 7642.7 \\
\texttt{bcsstk38} & \num{8032} & \num{355460} & A & 20.8 + 1118.7 & \texttt{nd3k} & \num{9000} & \num{3279690} & A & 133.0 + 1254.1 \\
\texttt{benzene} & \num{8219} & \num{242669} & A & 45.6 + 1145.2 & \texttt{olafu} & \num{16146} & \num{1015156} & A & 50.3 + 2249.8 \\
\texttt{cage12} & \num{130228} & \num{2032536} & A & 487.9 + 9069.6 & \texttt{qa8fm} & \num{66127} & \num{1660579} & A & 204.1 + 4605.2 \\
\texttt{cant} & \num{62451} & \num{4007383} & A & 264.4 + 4349.7 & \texttt{rma10} & \num{46835} & \num{2329092} & A & 132.2 + 6523.8 \\
\texttt{cfd2} & \num{123440} & \num{3085406} & A & 330.9 + 8596.5 & \texttt{venkat01} & \num{62424} & \num{1717792} & A & 139.8 + 4347.6 \\
\texttt{ct20stif} & \num{52329} & \num{2600295} & A & 149.3 + 7288.6 & \texttt{vibrobox} & \num{12328} & \num{301700} & A & 47.8 + 1717.6 \\
\texttt{dawson5} & \num{51537} & \num{1010777} & A & 108.9 + 7178.8 & & & & & \\
\end{tblr}
}
\end{table*}

\begin{figure*}[t]
  \centering
  \includegraphics[width=\textwidth]{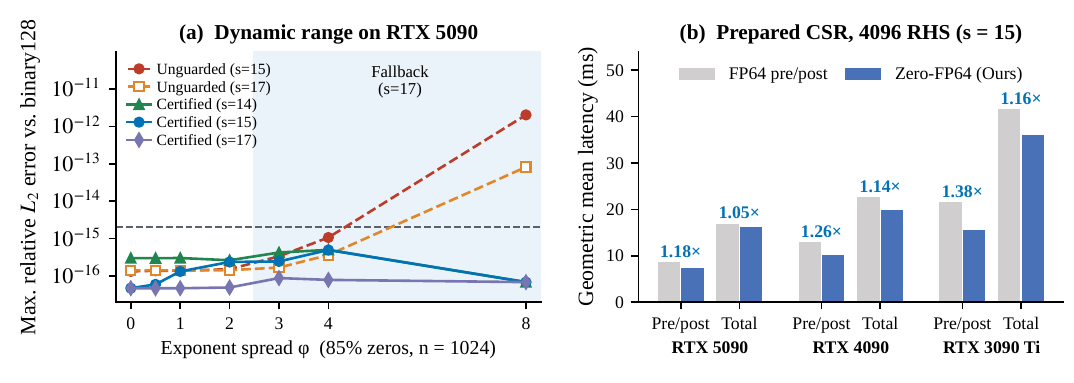}
  \caption{Certified dynamic-range accuracy and zero-\acrshort{fp64} pre/post latency. (a) Maximum empirical relative $L_2$ error of returned outputs against IEEE \texttt{binary128} across exponent spreads $\phi \in \{0, 0.5, 1, 2, 3, 4, 8\}$ on 85\%-sparse $1024\times1024$ inputs (three seeds, RTX~5090) for certified \SysName{} (\textup{Certified}, $s \in \{14, 15, 17\}$) and the earlier unguarded engine revision (\textup{Unguarded}, $s \in \{15, 17\}$). Shading marks the region ($\phi \ge 3$) where certified $s{=}17$ invokes fallback (full-matrix at $\phi{=}8$); the dashed line marks $\num{2e-15}$. (b) Geometric-mean pre/post-processing and total latencies across ten prepared \acrshort{csr} matrices ($\Nrhs{=}4096$, paired $s{=}15$ study) comparing native \acrshort{fp64} pre/post vs.\ zero-\acrshort{fp64} integer pre/post across three \acrshort{gpu} generations.}
  \label{fig:acc-zerofp64}
\end{figure*}

\Cref{fig:csr-multirhs}(b)--(c) show behavior across right-hand-side widths and repeated solves.
As $\Nrhs$ grows, strip indexing and shared-memory staging amortize across more columns: geometric-mean speedup rises steadily on RTX~5090 and RTX~4090, while RTX~3090~Ti rises through $\Nrhs{=}1024$ ($2.16\times$) and plateaus at $2.18\times$.
At $\Nrhs{=}64$, \CsrName{} averages \MetricCsrSixFourGmAda{}--\MetricCsrSixFourGmBlackwell{}$\times$ across the three \glspl{gpu} (beating tuned \texttt{cuSPARSE} on 18/25 active matrices on RTX~5090 and 15/25 on RTX~4090 and RTX~3090~Ti).
In \Cref{fig:csr-multirhs}(c), combining one matrix preparation with warm steady-state solve latency yields first-solve ($R{=}1$, $\Nrhs{=}4096$) geometric means of $1.94\times$ on RTX~5090 (min $0.83\times$), $1.89\times$ on RTX~4090 (min $0.86\times$), and $1.71\times$ on RTX~3090~Ti (min $0.65\times$), converging rapidly to steady-state speedups over repeated solves.
Below 64 columns on RTX~5090, a narrow-width sweep confirms that $\Nrhs < 64$ is a conservative routing cutoff: on \texttt{olafu}, native bypass leads \texttt{COND16} by $5.7\times$ at $\Nrhs{=}1$ (\SI{0.025}{\milli\second} vs.\ \SI{0.141}{\milli\second}) and $1.78\times$ at $\Nrhs{=}8$, whereas \texttt{COND16} already wins by $1.61\times$ at $\Nrhs{=}32$; on low-degree \texttt{G2\_circuit}, bypass stays $3.3$--$42.3\times$ faster across widths 1, 8, 32, and 64.

\Cref{tab:csr-work} lists all 27 SuiteSparse inputs alongside total retained preparation memory (condensed \texttt{COND16} residue planes, strip metadata, row bounds, and the retained fallback \gls{csr} copy) and working buffers at $\Nrhs{=}4096$ ($s{=}17$, excluding input/output $B$/$C$ arrays).
Retained preparation ranges from \SI{19.2}{\mega\byte} (\texttt{Kuu}) to \SI{487.9}{\mega\byte} (\texttt{cage12}), while working buffers scale with row count and panel cap ($2048$ or $4096$ columns depending on matrix order); automatic bypass avoids allocating any \texttt{COND16} working buffers on \texttt{G2\_circuit} and \texttt{epb3}.

\subsection{Certified Dynamic Range and Zero-FP64 Pre/Post Overhead}
\label{sec:eval-acc}

\Cref{fig:acc-zerofp64}(a) sweeps the exponent-spread parameter $\phi \in \{0, 0.5, 1, 2, 3, 4, 8\}$ on 85\%-sparse $1024\times1024$ matrices against an IEEE \texttt{binary128} reference on RTX~5090 across three seeds.
Without error certification, the earlier uncertified revision drifts to $\num{2.03e-12}$ ($s{=}15$) and $\num{8.21e-14}$ ($s{=}17$) at $\phi{=}8$ (and exceeds $\num{2.6e-14}$ at $s{=}14, \phi{=}4$).
Under certified \SysName{}, all 63 returned outputs across $s \in \{14, 15, 17\}$ keep empirical error against \texttt{binary128} below $\num{5.01e-16}$.
Increasing $s$ widens the zero-fallback operating window monotonically: $s{=}17$ certifies every column purely on the zero-\gls{fp64} datapath through $\phi{=}2$ (max observed error $\approx \num{4.94e-17}$) and keeps final error at $\approx \num{8.82e-17}$ for $\phi \in \{3, 4, 8\}$ via fallback (full-matrix via $B$-underflow at $\phi{=}8$, where active $B$ columns span ratios above $10^{20}$), whereas $s{=}15$ stays zero-fallback through $\phi{=}0.5$ ($\approx \num{5.98e-17}$) and $s{=}14$ triggers fallback across all tested $\phi$.

Replacing native \gls{fp64} pre- and post-processing with integer bit-level kernels reduces runtime on all three \glspl{gpu}.
\Cref{fig:acc-zerofp64}(b) compares two prepared \texttt{COND16} implementations (native \gls{fp64} pre/post versus zero-\gls{fp64} integer pre/post, paired $s{=}15$ study without column certification) across ten \gls{csr} matrices (\texttt{G2\_circuit}, \texttt{H2O}, \texttt{SiO}, \texttt{benzene}, \texttt{cage12}, \texttt{cfd2}, \texttt{ct20stif}, \texttt{exdata\_1}, \texttt{nd3k}, and \texttt{olafu}) at $\Nrhs{=}4096$.
Integer pre/post-processing runs \MetricZeroFpSixFourPpBlackwell{}$\times$ (RTX~5090), \MetricZeroFpSixFourPpAda{}$\times$ (RTX~4090), and \MetricZeroFpSixFourPpAmpere{}$\times$ (RTX~3090~Ti) faster than native \gls{fp64} pre/post stages, giving net end-to-end speedups of \MetricZeroFpSixFourEtwoEBlackwell{}$\times$, \MetricZeroFpSixFourEtwoEAda{}$\times$, and \MetricZeroFpSixFourEtwoEAmpere{}$\times$ on 1:64 \gls{fp64} \glspl{gpu}.

\begin{figure*}[t]
  \centering
  \includegraphics[width=\textwidth]{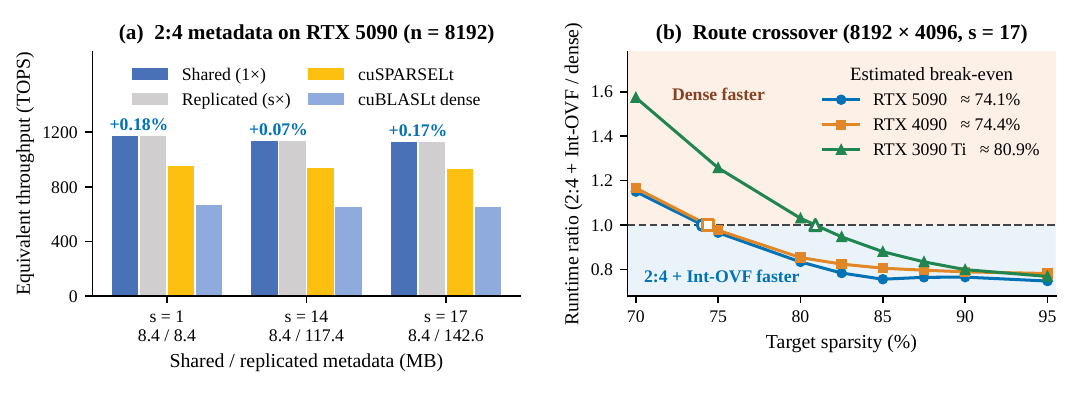}
  \caption{Metadata storage and integer-overflow routing crossover. (a) Shared ($1\times$, \SI{8.4}{\mega\byte}) vs.\ replicated ($s\times$, up to \SI{142.6}{\mega\byte}) 2:4 metadata throughput on RTX~5090 ($n{=}8192$) alongside \texttt{cuSPARSELt} and dense \texttt{cuBLASLt}. (b) Cross-generation runtime ratio $T(\text{2:4 + Int-OVF}) / T(\text{Dense})$ across 70--95\% uniform sparsity ($8192\times4096$, certified $s{=}17$), showing interpolated break-even crossovers at \MetricOvfCrossBlackwell{}\% (RTX~5090), \MetricOvfCrossAda{}\% (RTX~4090), and \MetricOvfCrossAmpere{}\% (RTX~3090~Ti).}
  \label{fig:ablation-ovf2}
\end{figure*}

\subsection{Mechanism Ablation and Integer-Overflow Routing Crossover}
\label{sec:eval-ablation}

\Cref{fig:ablation-ovf2} isolates shared 2:4 metadata and coalesced integer overflow (\texttt{Int-OVF}) routing on synthetic matrices.
In \Cref{fig:ablation-ovf2}(a), holding the 2:4 sparse \gls{int8} Tensor Core kernel fixed on RTX~5090 ($n{=}8192$, counterbalanced forward/reverse order) and switching from $s$ replicated per-plane masks (\SI{117.4}{\mega\byte} at $s{=}14$, \SI{142.6}{\mega\byte} at $s{=}17$) to one shared mask (\SI{8.4}{\mega\byte}) cuts metadata storage by $14$--$17\times$ with observed throughput differences of $+0.07\%$ ($s{=}14$) and $+0.17\%$ ($s{=}17$), comparable to the $+0.18\%$ difference in the single-plane control ($s{=}1$) where no cross-plane reuse occurs.

\Cref{fig:ablation-ovf2}(b) plots the median runtime ratio of \textup{Pure-2:4} + \texttt{Int-OVF} relative to \textup{Dense} mode across 70\% to 95\% uniform sparsity ($8192\times4096$, $s{=}17$, 144 runs across three \glspl{gpu}).
Every single run certifies all columns with zero retried columns (max observed $\errF \approx \num{\MetricOvfMaxRelErr}$ against single \texttt{DGEMM}), and all 72 forced route pairs (24 per \gls{gpu}) report identical global relative errors, consistent with the exact single-rounding integer equivalence established in \Cref{sec:design-zerofp64}.
Because \texttt{Int-OVF} eliminates floating-point residual overhead via coalesced transposed-$Q_B$ gathers, the linearly interpolated break-even shifts down to \SI{\MetricOvfCrossBlackwell}{\percent} on RTX~5090 (\texttt{sm\_120a}), \SI{\MetricOvfCrossAda}{\percent} on RTX~4090 (\texttt{sm\_89}), and \SI{\MetricOvfCrossAmpere}{\percent} on RTX~3090~Ti (\texttt{sm\_86}), cutting runtime by $25.2\%$ ($1.34\times$ faster) relative to dense emulation at 95\% sparsity on RTX~5090.

\subsection{On-Device Zero-FP64 vs.\ CPU Offloading and Analytical Regime Model}
\label{sec:eval-offload}

\begin{figure*}[t]
  \centering
  \includegraphics[width=\textwidth]{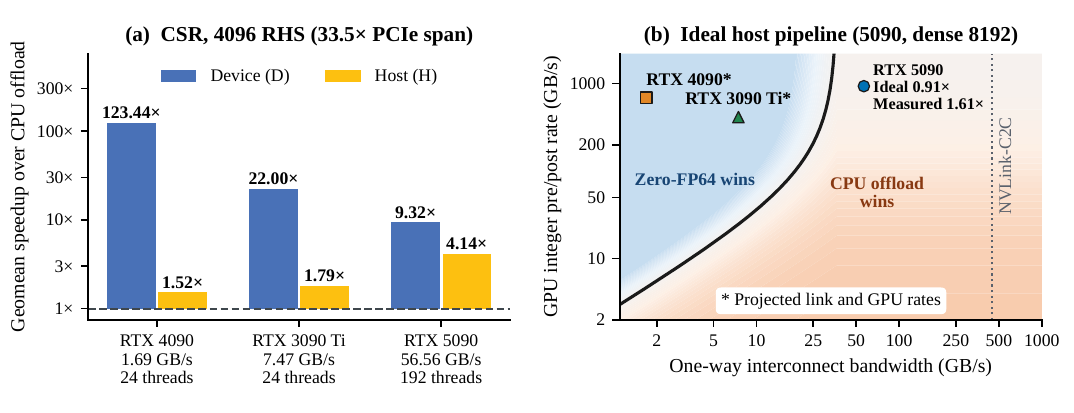}
  \caption{Empirical and analytical comparison between on-device zero-\acrshort{fp64} execution and multi-stream \acrshort{cpu} offloading (paired $s{=}15$ study). (a) Measured geometric-mean speedup across ten \acrshort{csr} matrices ($\Nrhs{=}4096$) ordered by measured \acrshort{pcie} bandwidth under device-resident ($D$) and host-resident ($H$) placement. (b) Ideal infinite-slab host-resident ($H$) phase diagram holding RTX~5090 dense $8192^3$ compute, \acrshort{cpu}, and duplex parameters fixed; asterisks (*) mark RTX~4090 and RTX~3090~Ti projected solely by link bandwidth and \acrshort{gpu} pre/post rate $(B, R_{\mathrm{gpu}})$, and the dotted line marks nominal \SI{450}{\giga\byte\per\second} NVLink-C2C.}
  \label{fig:cpu-offload}
\end{figure*}

On accelerators without native \gls{fp64} hardware, an alternative to on-device integer emulation is offloading Stage~1 quantization and Stage~4 \gls{crt} reconstruction to the host \gls{cpu} over overlapped \gls{dma} streams.
\Cref{fig:cpu-offload}(a) compares on-device integer execution against our pinned-memory OpenMP offload implementation across the ten representative \gls{csr} matrices at $\Nrhs{=}4096$ (paired $s{=}15$ study), ordered across the \MetricPcieSpan{}$\times$ measured \gls{pcie} bandwidth span (\SI{1.69}{\giga\byte\per\second} to \SI{56.56}{\giga\byte\per\second}).
When $B$ and $C$ are device-resident (mode~$D$), offloading adds two host round trips of expanded residue traffic, leaving on-device integer execution \MetricOffloadDevBlackwell{}$\times$ faster on the 192-core EPYC \gls{pcie}~5.0 server (\SI{56.56}{\giga\byte\per\second}), \MetricOffloadDevAmpere{}$\times$ faster on the desktop RTX~3090~Ti link (\SI{7.47}{\giga\byte\per\second}), and \MetricOffloadDevAda{}$\times$ faster on the RTX~4090 slot (\SI{1.69}{\giga\byte\per\second}).
In the one-shot host-resident regime (mode~$H$), where on-device execution also moves raw \gls{fp64} operands over \gls{pcie}, on-device integer execution stays \MetricOffloadHostBlackwell{}$\times$ faster on \gls{pcie}~5.0 (\MetricOffloadHostAmpere{}$\times$ and \MetricOffloadHostAda{}$\times$ on the slower links) because transferring $s{=}15$ \gls{int8} residue bytes instead of 8 \gls{fp64} bytes expands bidirectional link traffic by $15/8 = 1.875\times$ (rising further to $17/8 = 2.125\times$ under our primary $s{=}17$ configuration).

\begin{table}[t]
\centering
\caption{\normalfont Calibrated Hardware Rates Used by the Offload Model (GB/s, Except Dense \acrshort{int8} Throughput $F$ in TOPS).}
\label{tab:rates}
{\footnotesize
\begin{tblr}{
  width = \columnwidth,
  colspec = {X[1.5,l] r r r},
  row{1} = {font=\bfseries},
  hline{1,Z} = {0.8pt},
  hline{2} = {0.5pt},
  colsep = 3pt,
  rowsep = 0.9pt,
}
RTX Platform & 5090 & 4090 & 3090~Ti \\
H2D / D2H & 56.56 / 56.38 & 1.69 / 1.70 & 7.47 / 8.53 \\
Aggregate duplex & 96.87 & 2.70 & 8.39 \\
CPU threads & 192 & 24 & 24 \\
CPU dense conversion & 142.74 & 20.50 & 15.96 \\
CPU condensed conversion & 81.45 & 15.36 & 11.54 \\
CPU CRT & 212.85 & 38.77 & 25.90 \\
GPU dense conversion & 1187.66 & 710.65 & 643.86 \\
GPU CSR conversion & 1184.09 & 746.36 & 765.74 \\
GPU CRT & 769.04 & 673.01 & 304.41 \\
Dense INT8 $F$ (TOPS)\textsuperscript{*} & 511.54 & 545.32 & 202.95 \\
\end{tblr}
\par\smallskip
\textsuperscript{*}TOPS = tera-operations per second; H2D/D2H as in \Cref{tab:platforms}. Measured from the isolated synchronized $8192^3$ calibration run ($s{=}15$) combining \texttt{cuBLASLt} \acrshort{int8} multiplication and dense modulo reduction at factory defaults (\SI{32.24}{\milli\second} on RTX~5090 vs.\ \SI{30.24}{\milli\second} on RTX~4090).
}
\end{table}

To analyze how this trade-off shifts with interconnect and processor speed, we construct a finite-slab latency model with no fitted regression weights using the hardware rates in \Cref{tab:rates} (where \gls{gpu} conversion and \gls{crt} rates reuse calibration runs from the benchmarked platform and $G$ substitutes each run's measured Tensor Core multiplication time).
Let $N = \Nrhs$, $e_B = K N$, $e_C = M N$, and $V = 8(e_B + e_C)$ bytes.
Because conversion and reconstruction each touch $8 + s$ bytes per element, a processor $x$ with conversion rate $R_{x,b}$ and reconstruction rate $R_{x,c}$ incurs pre/post time
\begin{equation}
  I_x = (8 + s)\!\left(\frac{e_B}{R_{x,b}} + \frac{e_C}{R_{x,c}}\right),
  \label{eq:prepost-time}
\end{equation}
which simplifies for square $M = K$ to $[(8+s)/8]\,V / R_x$ using the harmonic mean $R_x$ of the two rates.
Under a square, symmetric-link approximation with unidirectional bandwidth $B$ and duplex efficiency $\eta = B_{\mathrm{dup}} / (2B)$, an ideal infinite-slab host-resident pipeline bounds latency as
\begin{align}
  T_{\mathrm{off}}^{(H)} &= \max\!\left\{\frac{s V}{16 \eta B},\; I_{\mathrm{cpu}},\; G\right\}, \label{eq:offload-model} \\
  T_{\mathrm{on}}^{(H)}  &= \max\!\left\{\frac{V}{2 \eta B},\; I_{\mathrm{gpu}} + G\right\}. \label{eq:ondev-model}
\end{align}
For device-resident solves ($D$), offloading reads raw $B$ and returns its residues before reading output residues and returning raw $C$, giving H2D volume $u = s e_B + 8 e_C$, D2H volume $v = 8 e_B + s e_C$, and duplex transfer time $L(u, v) = \max\{u / B_{\mathrm{H2D}},\; v / B_{\mathrm{D2H}},\; (u + v) / B_{\mathrm{dup}}\}$.
On-device execution runs in $T_{\mathrm{on}}^{(D)} = G + I_{\mathrm{gpu}}$, whereas our finite-slab offload implementation partitions $N$ into $p = N / w$ equal slabs ($w \mid N$, $w \in \{64, 128, 256, 1024\}$, pipeline depth $\min(3, p)$) and blends overlapped steady-state throughput with single-slab startup:
\begin{equation}
  T_{\mathrm{off}}^{(D)} = \left(1 - \frac{1}{p}\right)\max\{L(u,v),\; I_{\mathrm{cpu}},\; G\} + \frac{T_{\mathrm{ser}}}{p},
  \label{eq:offload-dev}
\end{equation}
where $T_{\mathrm{ser}}$ sums $G$, $I_{\mathrm{cpu}}$, and the four sequential transfers $L(0, 8e_B)$, $L(s e_B, 0)$, $L(0, s e_C)$, and $L(8e_C, 0)$.
Host-resident execution ($H$) applies the same $1/p$ startup weighting with $L(s e_B, s e_C)$ for offloading and $L(8e_B, 8e_C)$ for on-device execution, while one-shot host-prepared dense runs add host conversion of $A$ and a single $s M K$-byte transfer.

Across all \MetricModelPoints{} measured $s{=}15$ runs ($\ge \SI{0.5}{\milli\second}$) spanning the five device- and host-resident modes, substituting measured Tensor Core time for $G$ gives \MetricModelMedApe{}\% overall \gls{medape} ($10.28\%$ on RTX~5090, $2.48\%$ on RTX~4090, and $2.73\%$ on RTX~3090~Ti).
All 570 \gls{csr} runs and all 54 clustered-block runs stay below $\errF \le \num{2e-15}$ (restricting validation to those 624 runs gives $3.56\%$ \gls{medape}), while the 66 random-dense $8192$--$16384$ runs at $s{=}15$ deviate by $\errF \approx \num{3.1e-15}$--$\num{4.3e-15}$ against a single \texttt{DGEMM} call.

\Cref{fig:cpu-offload}(b) applies Eqs.~\eqref{eq:offload-model}--\eqref{eq:ondev-model} with $G = 2 s d e_C / F$ (effective inner dimension $d$) to locate the ideal host-resident crossover between offloading and on-device integer emulation.
Only for dense compute-heavy host-resident products ($d{=}8192$) can ideal infinite-slab offloading hide its $1.875\times$ residue transfer behind $G$: with RTX~5090 rates, the ideal boundary crosses at \SI{33.07}{\giga\byte\per\second} and gives $T_{\mathrm{off}}^{(H)} / T_{\mathrm{on}}^{(H)} = 0.91$ at \SI{56.56}{\giga\byte\per\second}, whereas finite-slab startup still leaves measured on-device execution $1.61\times$ faster (\SI{34.77}{\milli\second} vs.\ \SI{56.02}{\milli\second}).
For sparse workloads at nominal \SI{450}{\giga\byte\per\second} NVLink-C2C, setting $d{=}100$ predicts on-device speedups of $4.88\times$ (dense \gls{cpu} conversion) to $7.07\times$ (condensed \gls{csr} conversion); inferring effective $d \approx 424$--$2482$ directly from the ten measured RTX~5090 \gls{csr} multiplication times still yields a $3.37\times$ geometric-mean advantage for on-device integer execution.
Across both measured \gls{pcie} links and high-bandwidth coherent interconnects, small sparse multiplication times leave host conversion and expanded residue traffic exposed whenever $G$ is modest.

\section{Related Work}
\label{sec:related}

\begin{table*}[t]
  \centering
  \caption{\normalfont Comparison of \SysName{} Against Native Sparse Libraries and Floating-Point Emulation Frameworks.}
  \label{tab:related}
  {\footnotesize
  \begin{tblr}{
    width = \textwidth,
    colspec = {X[1.58,l] X[1.06,l] c X[0.98,c] X[1.08,c] X[1.20,c]},
    row{1} = {font=\bfseries},
    hline{1,Z} = {0.8pt},
    hline{2} = {0.5pt},
    colsep = 3.0pt,
    rowsep = 0.8pt,
  }
    Approach & Method / Format & TC Scaling & Core Datapath (0 \acrshort{fp64}?) & Fallback / Repair Path & Accuracy Target / Check \\
    \texttt{cuSPARSE} \acrshort{csr}/\acrshort{bsr} & Native \acrshort{fp64} sparse & N/A (1:64) & No & Native \acrshort{fp64} & Native \acrshort{fp64} \\
    ASpT \cite{hong2019aspt}, Sputnik \cite{gale2020sputnik}, RoDe \cite{pang2024rode} & Native \acrshort{fp32}/\acrshort{fp64} \acrshort{csr} & N/A & No & Native \acrshort{fp32}/\acrshort{fp64} & Native \\
    tSparse \cite{zachariadis2020tsparse}, DTC-SpMM \cite{fan2024dtcspmm} & Low-prec.\ TC\textsuperscript{*} & $1\times$ (low) & Yes (no \acrshort{fp64}) & None & Low precision only \\
    ozIMMU \cite{ootomo2024dgemm}, Uchino \cite{uchino2025enhancement} & Dense Ozaki-I & $O(s^2)$ & No & Native \acrshort{fp64} & Fixed slices \\
    GEMMul8 \cite{uchino2025scw} & Dense Ozaki-II (\acrshort{crt}) & $O(s)$ & No & Native \acrshort{fp64} & Moduli / fast mode \\
    \texttt{cuBLASLt} Emu \cite{nvidia2025cublasemu} & Dense fixed-pt.\textsuperscript{$\dagger$} & Adaptive & No & Native \acrshort{fp64} & Adaptive mantissa bits \\
    EmuSpMM \cite{sun2026emuspmm} & Positional sparse \acrshort{csr} & $54\times$ pairs & Yes (54-pair core) & \acrshort{gpu} repair: \acrshort{fp64}\textsuperscript{$\ddagger$} & Opt-in elem.\ $8u$ (+24--31\%) \\
    \textbf{\SysName{} (Proposed)} & \textbf{Sparse Ozaki-II (2:4/\acrshort{csr})} & \textbf{$O(s)$ ($s{=}17$)} & \textbf{Yes (\MetricZeroFpSixFourKernels{} core / \MetricStrictZeroKernels{} strict)} & \textbf{Col.\ retry or full (\acrshort{fp64}/\acrshort{cpu})}\textsuperscript{$\S$} & \textbf{Formal col.\ cert.\ ($\relL < \num{2e-15}$)} \\
  \end{tblr}
  }
  \\[2pt]
  {\footnotesize \textsuperscript{*}tSparse targets sparse--sparse multiplication (SpGEMM); DTC-SpMM targets \acrshort{spmm}. \textsuperscript{$\dagger$}Public API uses \texttt{CUBLAS\_COMPUTE\_64F\_EMULATED\_FIXEDPOINT}; Ozaki-II is noted as future work in \cite{nvidia2025cublasemu}. \textsuperscript{$\ddagger$}EmuSpMM runs \acrshort{gpu} repair in native \acrshort{fp64} and uses multi-limb Kulisch accumulation on Ascend vector units. \textsuperscript{$\S$}Overflow entries in 2:4 quartets merge in exact 192-bit integer arithmetic with zero \acrshort{fp64} residual kernel; bypass or uncertified columns use native \texttt{cuBLAS}/\texttt{cuSPARSE} in default builds or host OpenMP \texttt{long double} under \texttt{STRICT\_ZERO\_FP64=1}.}
\end{table*}

\Cref{tab:related} positions \SysName{} alongside native sparse libraries and floating-point emulation systems, separating core datapath execution from selective fallback paths and distinguishing each framework's numerical guarantee.

\subsection{Dense Floating-Point Emulation on Matrix Engines}
\label{sec:rel-dense}

Ozaki et al.\ \cite{ozaki2012errorfree} introduced error-free splitting of \gls{fp64} matrices into lower-precision slices so fast \gls{gemm} routines can emulate double precision.
Mukunoki et al.\ \cite{mukunoki2020dgemm} mapped Ozaki-I \texttt{DGEMM} onto \gls{fp16} Tensor Cores, Ootomo and Yokota \cite{ootomo2022recovering} recovered \gls{fp32} accuracy from \gls{fp16}/TF32 Tensor Cores via two-slice error correction, and Ootomo et al.\ \cite{ootomo2024dgemm} (\texttt{ozIMMU}) together with Uchino et al.\ \cite{uchino2025enhancement} moved \gls{fp64} splitting onto \gls{int8} integer matrix units.
Because positional Ozaki-I requires $O(s^2)$ slice products (typically 28--36 \gls{int8} \glspl{gemm} for \gls{fp64}), Ozaki, Uchino, and Imamura \cite{ozaki2026scheme2,uchino2025scw} formulated the \gls{crt}-based Ozaki scheme~II (GEMMul8), reducing \gls{int8} multiplications to linear $O(s)$ scaling.
Recent extensions study complex \gls{crt} \cite{uchino2026isc}, \gls{fp8} quantization \cite{uchino2026fp8}, \gls{fp4} limbs \cite{hayashi2026fp4}, and scale-invariant fast-mode scaling \cite{kawakami2026scaling}.
NVIDIA's \texttt{cuBLASLt} also provides fixed-point \gls{fp64} emulation on Tensor Cores (\texttt{CUBLAS\_COMPUTE\_64F\_EMULATED\_FIXEDPOINT}, with Ozaki-II noted as future work) \cite{nvidia2025cublasemu}.
All of these libraries target dense BLAS-3 workloads, and the \gls{crt}-based Ozaki-II implementations rely on native \gls{fp64} units for scaling and \gls{crt} reconstruction.
\SysName{} adapts Ozaki-II to sparse matrices through shared 2:4 metadata, \gls{csr}-native strip condensation, and a zero-\gls{fp64} core datapath combining integer quantization, coalesced integer overflow accumulation, and single-rounding 192-bit \gls{crt} reconstruction with a directed-rounding \gls{fp32} column error certificate.

\subsection{GPU Sparse Matrix Multiplication and Sparse Emulation}
\label{sec:rel-sparse}

Prior sparse \gls{gpu} libraries optimize native \gls{spmm} via adaptive tiling (ASpT \cite{hong2019aspt}) and load-balanced row splitting (Sputnik \cite{gale2020sputnik}, RoDe \cite{pang2024rode}), or use low-precision Tensor Cores for block-condensed \gls{spmm} (DTC-SpMM \cite{fan2024dtcspmm}), sparse--sparse multiplication (tSparse \cite{zachariadis2020tsparse}), and 2:4 structured sparsity \cite{mishra2021accelerating}.
Native \gls{fp64} sparse kernels remain constrained by 1:64 \gls{fp64} throughput on consumer and inference \glspl{gpu} (and native \gls{fp64} is absent on several AI accelerators), while low-precision Tensor Core sparse kernels do not preserve \gls{fp64} accuracy.

The concurrent preprint EmuSpMM \cite{sun2026emuspmm} (with no public code available during our evaluation) emulates \gls{fp64} \gls{spmm} using positional 62-bit slicing with 54 active \gls{int8} slice-pair products per tile and cyclic L2-ring staging.
Positional slicing avoids \gls{crt} reconstruction when intra-row spreads stay narrow, while its 54 slice-pair products per tile represent $3.2\times$ more matrix-product terms than Ozaki-II at $s{=}17$ (a term-count ratio, not a direct speedup comparison).
The two systems also target complementary accuracy contracts: EmuSpMM's opt-in exponent-margin check targets elementwise $8u$ bounds at 24.2--31.3\% median \gls{gpu} overhead and invokes native \gls{fp64} repair on \glspl{gpu}.
\SysName{} instead combines linear-$O(s)$ \gls{crt} emulation with block and \gls{csr}-native layouts, removes native \gls{fp64} from its entire emulation datapath, and certifies column-wise $\relL < \num{2e-15}$ via directed-rounding \gls{fp32} bounds—selectively retrying only uncertified columns and falling back matrix-wide on non-finite or $B$-underflow triggers (via native libraries or host \texttt{long double} in strict zero-\gls{fp64} builds).

\section{Conclusion}
\label{sec:conclusion}

We presented \SysName{}, a structure-aware sparse Ozaki-II engine that recovers certified double-precision accuracy on \gls{int8} Tensor Cores without issuing native \gls{fp64} instructions along its core datapath.
By sharing 2:4 masks across all $s$ residue planes, condensing irregular \gls{csr} strips into bank-conflict-free tiles, merging overfull 2:4 entries in exact 192-bit integer arithmetic before single IEEE-754 rounding, and verifying output columns with a directed-rounding \gls{fp32} error certificate, \SysName{} turns sparse \gls{fp64} \gls{spmm} into an integer, \gls{fp32}, and Tensor Core workload across Ampere, Ada Lovelace, and Blackwell \glspl{gpu}.

Two architectural lessons transfer directly to future low-precision scientific accelerators.
First, keeping quantization, overflow accumulation, and \gls{crt} reconstruction on-device beats host \gls{cpu} offloading whenever sparse multiplication time is modest: transferring $s$ \gls{int8} residue planes inflates interconnect volume by $s/8$, leaving on-device execution far ahead across both measured \gls{pcie} links and high-bandwidth \gls{cpu}--\gls{gpu} interconnects.
Second, pairing exact single-rounding integer accumulation with a per-column directed-rounding certificate avoids both uncertified cancellation and unnecessary whole-matrix recomputation, retaining fast certified execution on 99.86\% of square dense columns and 99.88\% of 4096-\gls{rhs} \gls{csr} columns even on ill-conditioned meshes such as \texttt{bcsstk38}, while falling back matrix-wide on non-finite inputs or outputs, active nonzero $B$-entry underflow, or all-column failure.

Three natural directions remain for future work: validating the strict zero-\gls{fp64} host-fallback build directly on accelerators with no \gls{fp64} hardware, extending column certification to lightweight entrywise bounds, and supporting adaptive per-slab modulus counts on extreme dynamic ranges.

\FloatBarrier
\bibliographystyle{IEEEtran}
\bibliography{references}

\begin{thebibliography}{10}
\providecommand{\url}[1]{#1}
\csname url@samestyle\endcsname
\providecommand{\newblock}{\relax}
\providecommand{\bibinfo}[2]{#2}
\providecommand{\BIBentrySTDinterwordspacing}{\spaceskip=0pt\relax}
\providecommand{\BIBentryALTinterwordstretchfactor}{4}
\providecommand{\BIBentryALTinterwordspacing}{\spaceskip=\fontdimen2\font plus
\BIBentryALTinterwordstretchfactor\fontdimen3\font minus
  \fontdimen4\font\relax}
\providecommand{\BIBforeignlanguage}[2]{{%
\expandafter\ifx\csname l@#1\endcsname\relax
\typeout{** WARNING: IEEEtran.bst: No hyphenation pattern has been}%
\typeout{** loaded for the language `#1'. Using the pattern for}%
\typeout{** the default language instead.}%
\else
\language=\csname l@#1\endcsname
\fi
#2}}
\providecommand{\BIBdecl}{\relax}
\BIBdecl

\bibitem{higham2002accuracy}
N.~J. Higham, \emph{Accuracy and Stability of Numerical Algorithms},
  2nd~ed.\hskip 1em plus 0.5em minus 0.4em\relax Philadelphia, PA, USA: SIAM,
  2002.

\bibitem{saad2003iterative}
Y.~Saad, \emph{Iterative Methods for Sparse Linear Systems}, 2nd~ed.\hskip 1em
  plus 0.5em minus 0.4em\relax Philadelphia, PA, USA: SIAM, 2003.

\bibitem{ieee754_2019}
\emph{{IEEE} Standard for Floating-Point Arithmetic}, IEEE Std. 754-2019, 2019.

\bibitem{ozaki2012errorfree}
K.~Ozaki, T.~Ogita, S.~Oishi, and S.~M. Rump, ``Error-free transformations of
  matrix multiplication by using fast routines of matrix multiplication and its
  applications,'' \emph{Numerical Algorithms}, vol.~59, no.~1, pp. 95--118,
  2012.

\bibitem{ootomo2024dgemm}
H.~Ootomo, K.~Ozaki, and R.~Yokota, ``{DGEMM} on integer matrix multiplication
  unit,'' \emph{The International Journal of High Performance Computing
  Applications}, vol.~38, no.~4, pp. 297--313, 2024.

\bibitem{ozaki2026scheme2}
K.~Ozaki, Y.~Uchino, and T.~Imamura, ``Ozaki scheme {II}: A {GEMM}-oriented
  emulation of floating-point matrix multiplication using an integer modular
  technique,'' \emph{The International Journal of High Performance Computing
  Applications}, Jul. 2026, {OnlineFirst}, doi: 10.1177/10943420261467787.

\bibitem{uchino2025scw}
Y.~Uchino, K.~Ozaki, and T.~Imamura, ``High-performance and power-efficient
  emulation of matrix multiplication using {INT8} matrix engines,'' in
  \emph{Proceedings of the SC '25 Workshops of the International Conference for
  High Performance Computing, Networking, Storage and Analysis}.\hskip 1em plus
  0.5em minus 0.4em\relax ACM, 2025, pp. 1824--1831.

\bibitem{mukunoki2020dgemm}
D.~Mukunoki, K.~Ozaki, T.~Ogita, and T.~Imamura, ``{DGEMM} using {Tensor
  Cores}, and its accurate and reproducible versions,'' in \emph{High
  Performance Computing (ISC High Performance 2020)}, ser. Lecture Notes in
  Computer Science, vol. 12151.\hskip 1em plus 0.5em minus 0.4em\relax
  Springer, 2020, pp. 230--248.

\bibitem{nvidia2025cublasemu}
\BIBentryALTinterwordspacing
C.~Brower, J.~Gunnels, and G.~Lopez, ``Unlocking {Tensor Core} performance with
  floating point emulation in {cuBLAS},'' NVIDIA Technical Blog, Oct. 2025,
  published Oct.~24, 2025; accessed Dec.~2026. [Online]. Available:
  \url{https://developer.nvidia.com/blog/unlocking-tensor-core-performance-with-floating-point-emulation-in-cublas/}
\BIBentrySTDinterwordspacing

\bibitem{kawakami2026scaling}
\BIBentryALTinterwordspacing
S.~Kawakami and D.~Takahashi, ``Improved scaling for fast mode of {Ozaki}
  scheme {II},'' arXiv:2606.29129 [cs.MS], 2026. [Online]. Available:
  \url{https://arxiv.org/abs/2606.29129}
\BIBentrySTDinterwordspacing

\bibitem{davis2011suitesparse}
T.~A. Davis and Y.~Hu, ``The {University of Florida} sparse matrix
  collection,'' \emph{ACM Transactions on Mathematical Software}, vol.~38,
  no.~1, pp. 1:1--1:25, 2011.

\bibitem{hong2019aspt}
C.~Hong, A.~Sukumaran-Rajam, I.~Nisa, K.~Singh, and P.~Sadayappan, ``Adaptive
  sparse tiling for sparse matrix multiplication,'' in \emph{Proceedings of the
  24th ACM SIGPLAN Symposium on Principles and Practice of Parallel Programming
  (PPoPP)}.\hskip 1em plus 0.5em minus 0.4em\relax ACM, 2019, pp. 300--314.

\bibitem{gale2020sputnik}
T.~Gale, M.~Zaharia, C.~Young, and E.~Elsen, ``Sparse {GPU} kernels for deep
  learning,'' in \emph{SC20: International Conference for High Performance
  Computing, Networking, Storage and Analysis}.\hskip 1em plus 0.5em minus
  0.4em\relax IEEE, Nov. 2020, pp. 1--14.

\bibitem{pang2024rode}
M.~Pang, X.~Fei, P.~Qu, Y.~Zhang, and Z.~Li, ``A row decomposition-based
  approach for sparse matrix multiplication on {GPUs},'' in \emph{Proceedings
  of the 29th ACM SIGPLAN Annual Symposium on Principles and Practice of
  Parallel Programming (PPoPP)}.\hskip 1em plus 0.5em minus 0.4em\relax ACM,
  2024, pp. 377--389.

\bibitem{zachariadis2020tsparse}
O.~Zachariadis, N.~Satpute, J.~G{\'o}mez-Luna, and J.~Olivares, ``Accelerating
  sparse matrix--matrix multiplication with {GPU} {Tensor Cores},''
  \emph{Computers \& Electrical Engineering}, vol.~88, p. 106848, 2020.

\bibitem{fan2024dtcspmm}
R.~Fan, W.~Wang, and X.~Chu, ``{DTC-SpMM}: Bridging the gap in accelerating
  general sparse matrix multiplication with {Tensor Cores},'' in
  \emph{Proceedings of the 29th ACM International Conference on Architectural
  Support for Programming Languages and Operating Systems (ASPLOS)},
  vol.~3.\hskip 1em plus 0.5em minus 0.4em\relax ACM, 2024, pp. 253--267.

\bibitem{uchino2025enhancement}
Y.~Uchino, K.~Ozaki, and T.~Imamura, ``Performance enhancement of the {Ozaki}
  scheme on integer matrix multiplication unit,'' \emph{The International
  Journal of High Performance Computing Applications}, vol.~39, no.~3, pp.
  462--476, 2025.

\bibitem{sun2026emuspmm}
\BIBentryALTinterwordspacing
J.~Sun, J.~Lin, M.~Lu, and G.~Sun, ``{EmuSpMM}: Emulating {FP64} sparse
  matrix-matrix multiplication on {AI}-centric accelerators,'' arXiv:2612.22735
  [cs.DC], Dec. 2026. [Online]. Available:
  \url{https://arxiv.org/abs/2612.22735}
\BIBentrySTDinterwordspacing

\bibitem{ootomo2022recovering}
H.~Ootomo and R.~Yokota, ``Recovering single precision accuracy from {Tensor
  Cores} while surpassing the {FP32} theoretical peak performance,'' \emph{The
  International Journal of High Performance Computing Applications}, vol.~36,
  no.~4, pp. 475--491, 2022.

\bibitem{uchino2026isc}
Y.~Uchino, Q.~Ma, T.~Imamura, K.~Ozaki, and P.~L. Gutsche, ``Emulation of
  complex matrix multiplication based on the {Chinese Remainder Theorem},'' in
  \emph{ISC High Performance 2026 Research Paper Proceedings (41st
  International Conference)}.\hskip 1em plus 0.5em minus 0.4em\relax IEEE, Jun.
  2026, pp. 1--12.

\bibitem{uchino2026fp8}
\BIBentryALTinterwordspacing
Y.~Uchino, K.~Ozaki, and T.~Imamura, ``Double-precision matrix multiplication
  emulation via {Ozaki-II} scheme with {FP8} quantization,'' in
  \emph{Proceedings of the International Conference for High Performance
  Computing, Networking, Storage and Analysis (SC26)}.\hskip 1em plus 0.5em
  minus 0.4em\relax Chicago, IL, USA: IEEE, 2026, pp. 1477--1503,
  arXiv:2603.10634. [Online]. Available: \url{https://arxiv.org/abs/2603.10634}
\BIBentrySTDinterwordspacing

\bibitem{hayashi2026fp4}
\BIBentryALTinterwordspacing
S.-i. Hayashi, D.~Mukunoki, T.~Hoshino, and T.~Katagiri, ``{DGEMM} with {Ozaki}
  scheme {I/II} on {FP4} {Tensor Cores}: A base-13 {E2M1} limb
  representation,'' arXiv:2608.06812 [cs.DC], 2026. [Online]. Available:
  \url{https://arxiv.org/abs/2608.06812}
\BIBentrySTDinterwordspacing

\bibitem{mishra2021accelerating}
\BIBentryALTinterwordspacing
A.~Mishra, J.~A. Latorre, J.~Pool \emph{et~al.}, ``Accelerating sparse deep
  neural networks,'' arXiv:2104.08378 [cs.LG], Apr. 2021. [Online]. Available:
  \url{https://arxiv.org/abs/2104.08378}
\BIBentrySTDinterwordspacing

\end{thebibliography}

\end{document}